\documentclass[fleqn,usenatbib]{mnras}

\usepackage{newtxtext,newtxmath}

\usepackage[T1]{fontenc}

\DeclareRobustCommand{\VAN}[3]{#2}
\let\VANthebibliography\thebibliography
\def\thebibliography{\DeclareRobustCommand{\VAN}[3]{##3}\VANthebibliography}

\usepackage{graphicx}   
\usepackage{amsmath}    

\title[Masses and orbital architecture of HD 8375]{Dynamical masses and three-dimensional orbital architecture of the hierarchical triple HD~8375 with Gaia DR4 epoch astrometry}

\author[Y. Zhu et al.]{
Yiming Zhu,$^{1,2}$\thanks{Corresponding authors. E-mail: ymzhu@niaot.ac.cn (YZ),\newline gzhao@niaot.ac.cn (GZ), jpdou@niaot.ac.cn (JD)}
Gang Zhao$^{1,2}$\footnotemark[1]
and Jiangpei Dou$^{1,2}$\footnotemark[1]\\
$^{1}$Nanjing Institute of Astronomical Optics $\&$ Technology, Chinese Academy of Sciences, Nanjing 210042, China\\
$^{2}$CAS Key Laboratory of Astronomical Optics $\&$ Technology, Nanjing Institute of Astronomical Optics $\&$ Technology, Nanjing 210042, China
}

\date{Accepted XXX. Received YYY; in original form ZZZ}
\pubyear{\the\year{}}

\begin{document}
\label{firstpage}
\pagerange{\pageref{firstpage}--\pageref{lastpage}}
\maketitle

\begin{abstract}
For the hierarchical triple HD~8375, previous radial-velocity (RV) and direct-imaging observations leave the inner orbital orientation and the physical orbit of the tertiary incompletely constrained. To determine the dynamical masses of HD~8375~B and C, their three-dimensional orbital architecture, and the present-day secular dynamics, we jointly fit ground-based and Gaia RVs, Keck/NIRC2 positions, and Gaia DR4 along-scan (AL) epoch astrometry with a double-Keplerian model, accounting for primary-mass uncertainty and assuming negligible companion fluxes. We compare this solution with a fit without AL astrometry, test it against Hipparcos--Gaia proper-motion anomalies, and perform 1\,Myr secular integrations for 128 initial conditions from the joint posterior. Including Gaia AL astrometry breaks the mass--inclination degeneracy of the inner binary, yielding $M_B=0.2761^{+0.0056}_{-0.0054}\,M_\odot$. The joint solution also markedly alters the outer orbit, giving $M_C=0.505^{+0.013}_{-0.012}\,M_\odot$, a period of $72.4^{+13.0}_{-9.5}$\,yr, and an eccentricity of $0.536^{+0.042}_{-0.038}$. The mutual inclination is constrained to $\Phi=16.5^{+3.2}_{-3.4}{}^\circ$. Predicted proper-motion anomalies are broadly consistent with the Hipparcos--Gaia measurements. The secular integrations reveal no large-amplitude Kozai--Lidov oscillations, with the inner eccentricity remaining below 0.020 at all recorded epochs, both with and without relativistic precession. HD~8375 is thus a mildly misaligned hierarchical triple whose present configuration does not favour large-amplitude eccentricity excitation. Our results demonstrate that Gaia DR4 epoch astrometry, combined with RVs and direct imaging, can constrain the physical orbits and three-dimensional architectures of hierarchical multiple systems.
\end{abstract}

\begin{keywords}
astrometry -- celestial mechanics -- binaries: spectroscopic -- binaries: visual -- stars: fundamental parameters -- stars: individual: HD~8375
\end{keywords}

\section{Introduction}
\label{sec:introduction}

The masses and orbital architectures of hierarchical stellar systems provide important observational constraints on their formation and dynamical evolution. In hierarchical triples, the relative orientation of the inner and outer orbits is of particular interest because it reflects the system's angular-momentum history and influences its secular interactions \citep{2017ApJ...844..103T,2026ApJ...998..151T}. Under suitable orbital configurations, gravitational perturbations from the tertiary companion can induce large-amplitude eccentricity oscillations in the inner binary through the Kozai--Lidov (KL) mechanism \citep{1962AJ.....67..591K,1962P&SS....9..719L,2016ARA&A..54..441N}. Measuring both dynamical masses and the mutual inclination is therefore necessary to assess the secular evolution of a triple system.

Obtaining a complete orbital solution for a hierarchical triple remains observationally challenging, particularly when the inner binary is spatially unresolved and the outer orbital period exceeds the observing baseline. Radial velocities (RVs) constrain the spectroscopic orbital elements and mass function but cannot independently determine the orbital inclination or longitude of the ascending node. Direct imaging provides relative astrometric positions that constrain the projected separation and orbital motion of a resolved companion, although strong degeneracies may remain when only a small fraction of the orbit is observed. Absolute astrometry provides complementary information through the reflex motion of the host star or the photocentre motion of an unresolved system. Combining these observables tightens constraints on companion masses and orbital orientations \citep{2017ApJ...838...54T,2021AJ....162..186B}. To date, unambiguous mutual-inclination measurements have largely been limited to compact eclipsing or triply eclipsing triples with outer periods of a few years or less, and to bright systems amenable to optical long-baseline interferometry. Field triples containing an unresolved inner binary and a decades-long outer companion remain sparsely sampled in three dimensions.

HD~8375 (HIP~6512) is a hierarchical triple system whose primary is an evolved G8IV subgiant ($R_A=3.7\pm0.2\,R_\odot$; \citealt{2013ApJ...771...46C}). It consists of a single-lined spectroscopic binary, AB, with an orbital period of approximately 84 days, and a spatially resolved tertiary companion, C. The tertiary was initially inferred from a long-term RV acceleration and subsequently detected through high-contrast imaging with Keck/NIRC2 by \citet{2013ApJ...771...46C}. Combining the projected separation of C with the measured RV acceleration, they established a dynamical lower mass limit of $0.297\,M_\odot$. However, direct-imaging observations are available at only three epochs spanning less than two years, leaving the long-period outer orbit incompletely constrained. Moreover, spectroscopy alone does not resolve the mass--inclination degeneracy of the inner binary, preventing a full determination of the relative orientation of the two orbits from these observations.

The fourth Gaia data release (DR4; \citealt{2016A&A...595A...1G,2026arXiv261206191G}) enables direct modelling of unresolved photocentric motion from individual astrometric measurements rather than relying solely on catalogue-level orbital or acceleration solutions \citep{2026arXiv261203167H}. For this system, the Gaia non-single-star (NSS) catalogue provides an astrometric solution in which the inner orbit is represented by a Keplerian model and the longer-term motion by acceleration and jerk terms \citep{2026arXiv261202820S}. Although this parameterisation accounts for the curvature of the astrometric trajectory over the Gaia observing window, it does not explicitly determine the physical orbit of the tertiary companion. Epoch along-scan (AL) astrometry allows both orbital contributions to be modelled directly at the observed times and scan angles. Combined with RVs and direct-imaging measurements, this approach links the long-term spectroscopic and astrometric variations to a common outer orbit while simultaneously constraining the orientation of the inner binary.

In this work, we jointly fit ground-based and Gaia RVs, Keck/NIRC2 direct-imaging measurements, and Gaia DR4 epoch AL astrometry with a double-Keplerian model to determine the dynamical masses and three-dimensional orbital architecture of HD~8375. We quantify the constraints provided by the Gaia AL measurements by comparing this joint fit with an orbital solution based on RVs and direct imaging alone. We also compare the joint solution with Hipparcos--Gaia proper-motion anomalies, which are not included in the orbital fit, and investigate the secular dynamics of the resulting orbital configuration. The observations and orbital modelling framework are described in Sections~\ref{sec:obs} and \ref{sec:methods}, respectively. The orbital solutions and three-dimensional architecture are presented in Section~\ref{sec:results}. In Section~\ref{sec:discussion}, we compare these results with previous studies, Hipparcos--Gaia astrometry, and known triple architectures, and we examine the secular dynamics. Our conclusions are summarised in Section~\ref{sec:conclusions}.

\section{Observations}
\label{sec:obs}

We combine archival RVs, Keck/NIRC2 direct imaging, and epoch astrometry from Gaia DR4 to constrain the inner and outer orbits of HD~8375 (Gaia DR4 source 319946961581873280). Table~\ref{tab:data} summarises the observations used in our orbital analysis. In addition, we use historical absolute astrometry from the Hipparcos--Gaia Catalog of Accelerations to check the joint orbital solution.

\begin{table}
\caption{Summary of the observations of HD~8375.}
\label{tab:data}
\centering
\small
\renewcommand{\arraystretch}{1.10}
\begin{tabular*}{\linewidth}{@{\extracolsep{\fill}}lrcr@{}}
\hline
Instrument & $N$ & Epoch (yr) & Median $\sigma$ \\
\hline
\multicolumn{4}{l}{\textit{Radial velocities}} \\[2pt]
Hamilton (CLS)    & 24 & 2004--2007 & $5.96\,\mathrm{m\,s^{-1}}$ \\
Hamilton (TRENDS) & 15 & 2005--2009 & $6.86\,\mathrm{m\,s^{-1}}$ \\
HIRES             & 22 & 2012--2015 & $1.08\,\mathrm{m\,s^{-1}}$ \\
Gaia RVS          & 37 & 2014--2020 & $152.10\,\mathrm{m\,s^{-1}}$ \\
\hline
\multicolumn{4}{l}{\textit{Direct imaging}} \\[2pt]
Keck/NIRC2 &   3 & 2010--2012 & 2.8\,mas \\
\hline
\multicolumn{4}{l}{\textit{Astrometry}} \\[2pt]
Gaia AL    & 429 & 2015--2020 & 0.096\,mas \\
\hline
\end{tabular*}
\par\smallskip
\begin{minipage}{\linewidth}
    \small
    \textit{Notes.} The NIRC2 uncertainties refer to the measured angular separations. The Gaia AL data comprise 429 individual CCD measurements across 61 field-of-view transits.
\end{minipage}
\end{table}

\subsection{Radial velocities}
\label{sec:obs_rv}

The ground-based RVs are drawn from the California Legacy Survey (CLS; \citealt{2021ApJS..255....8R}) and the TRENDS high-contrast imaging survey \citep{2013ApJ...771...46C}. The CLS data comprise 24 measurements from the Hamilton spectrograph at Lick Observatory and 22 from the post-2004 HIRES spectrograph at Keck Observatory. After removing observations common to both surveys, we supplement these with 15 Hamilton measurements from \citet{2013ApJ...771...46C}, yielding 61 independent ground-based RVs. We assign separate RV zero points to the two Hamilton data sets to account for potential differences in their velocity calibration.

We also include epoch RVs from the Gaia Radial Velocity Spectrometer (RVS; \citealt{2026arXiv261204042B}), retrieved from the DR4 \texttt{rvs\_epoch\_parameters\_single} data product. We first select valid single-lined measurements with finite velocities and positive uncertainties, keeping one measurement per transit, which yields 40 epochs. Of these 40 measurements, we retain the 37 epochs used in the Gaia NSS single-lined spectroscopic binary (SB1) solution \citep{2026arXiv261207386D}. These 37 RVs have a median reported uncertainty of $152.10\,\mathrm{m\,s^{-1}}$.

In total, the combined RV data set comprises 98 measurements spanning approximately 15 years. The ground-based data precisely constrain the short-period orbit of B and the long-term RV trend from C. The Gaia RVs extend the temporal baseline and overlap with the Gaia astrometric observations. We use this same RV data set in both orbital fits considered in this work. The complete set of RV measurements used in the orbital analysis is provided in Table~\ref{tab:rvdata}.

\subsection{Direct imaging}
\label{sec:obs_relative}

The outer companion HD~8375~C was directly imaged at three epochs between 2010 and 2012 with the NIRC2 camera and adaptive optics system at Keck Observatory \citep{2013ApJ...771...46C}. Over this 682-day baseline, the angular separation decreased from $326.0\pm4.5$ to $285.5\pm1.1$\,mas and the position angle from $48.9\pm0.8^\circ$ to $39.9\pm0.3^\circ$. These observations trace the projected motion of C relative to the unresolved inner binary, providing spatial constraints on its orbit that complement the RVs.

For the orbital analysis, we convert the measured separation $\rho$ and position angle $\theta$ (defined east of north) into eastward and northward Cartesian offsets on the tangent plane, $x = \Delta\alpha^\ast = \rho\sin\theta$ and $y = \Delta\delta = \rho\cos\theta$. We obtain the corresponding covariance matrices by propagating the uncertainties in $\rho$ and $\theta$ through the Jacobian of this transformation, assuming uncorrelated separation and position-angle errors.

\subsection{Gaia epoch astrometry}
\label{sec:obs_gaia}

Gaia DR4 provides individual charge-coupled device (CCD) astrometric measurements, enabling direct orbital fits to the astrometric time series rather than to catalogue-level orbital solutions \citep{2026arXiv261203167H}. For HD~8375, the \texttt{epoch\_astrometry} data product contains observations from 70 field-of-view transits, from which 578 individual AL measurements were retained in the astrometric global iterative solution (AGIS).

To restrict our analysis to the measurements selected by the Gaia NSS processing \citep{2026arXiv261204623A}, we cross-match the epoch astrometry with the CCD and transit selection flags in \texttt{nss\_epoch\_flags}. The resulting data set comprises 429 AL measurements across 61 field-of-view transits, spanning approximately 5.03 years from January 2015 to January 2020, with a median formal uncertainty of 0.096\,mas. Because this selection is inherited from the NSS processing, it may depend on the adopted catalogue orbital model.

For each CCD observation, we use the AL abscissa, its uncertainty, the scan position angle, the AL parallax factor, and the transit identifier. Direct imaging provides two-dimensional positions on the sky, whereas each Gaia AL measurement constrains only the instantaneous projection of the photocentre position onto the scanning direction. We therefore model the orbits directly in AL space, retaining individual CCD measurements rather than averaging them within each transit.

All orbital calculations use barycentric Julian dates in barycentric dynamical time (BJD$_{\mathrm{TDB}}$), while the Gaia astrometric reference epoch is kept at J2017.5 in barycentric coordinate time (TCB). Time-scale transformations and barycentric light-travel-time corrections are performed using \texttt{Astropy} \citep{2022ApJ...935..167A}, following the conventions of \citet{2010PASP..122..935E}. We account for correlations between CCD measurements within the same field-of-view transit as described in Section~\ref{sec:like}.

\subsection{Hipparcos--Gaia astrometry}
\label{sec:obs_hgca}

To test our joint orbital solution against earlier absolute astrometry, we use the Gaia EDR3 edition of the Hipparcos--Gaia Catalog of Accelerations (HGCA; \citealt{2021ApJS..254...42B}). It provides three cross-calibrated proper motions: those from Hipparcos and Gaia EDR3, together with the long-baseline proper motion derived from the positional difference between the two missions. For each mission, we define the proper-motion anomaly as the difference between its short-term proper motion and the long-baseline proper motion, $\Delta\boldsymbol{\mu}_{j} = \boldsymbol{\mu}_{j} - \boldsymbol{\mu}_{\mathrm{HG}}$ for $j \in \{\mathrm{H},\mathrm{G}\}$, where H and G denote Hipparcos and Gaia EDR3, respectively.

We exclude the HGCA measurements from the joint likelihood and reserve them for a posterior predictive comparison in Section~\ref{sec:hgca}. This avoids treating the Gaia EDR3 and DR4 astrometry as independent constraints despite their overlapping baselines. 

\section{Methods}
\label{sec:methods}

\subsection{Orbital model}
\label{sec:orbit}

We model HD~8375 as a hierarchical triple system with two Keplerian orbits in Jacobi coordinates, jointly constrained by RVs, direct imaging, and absolute astrometry (e.g. \citealt{2021AJ....162..186B}). This double-Keplerian model neglects mutual gravitational perturbations between the companions; we examine the resulting secular dynamical effects separately in Section~\ref{sec:secular}. Let $\boldsymbol{R}_A$, $\boldsymbol{R}_B$, and $\boldsymbol{R}_C$ denote the position vectors of the three components relative to the triple-system barycentre. The inner and outer separation vectors are defined as $\boldsymbol{r}_B=\boldsymbol{R}_B-\boldsymbol{R}_A$ and $\boldsymbol{r}_C=\boldsymbol{R}_C-\boldsymbol{R}_{AB}$, where $\boldsymbol{R}_{AB}$ is the barycentre of the inner binary. With $M_{AB}=M_A+M_B$ and $M_{ABC}=M_{AB}+M_C$, the position of the primary relative to the system barycentre is
\begin{equation}
    \boldsymbol{R}_A=-\frac{M_B}{M_{AB}}\boldsymbol{r}_B-\frac{M_C}{M_{ABC}}\boldsymbol{r}_C.
    \label{eq:reflex}
\end{equation}
The model RV is obtained from the line-of-sight component of the corresponding reflex velocity, with an independent velocity zero point $\gamma_j$ added for each RV data set $j$.

Each Keplerian orbit is described by six orbital elements: the orbital period $P$, time of periastron passage $T_{\rm p}$, eccentricity $e$, argument of periastron $\omega$, inclination $i$, and longitude of ascending node $\Omega$, with subscripts $B$ and $C$ denoting the inner and outer orbits, respectively. We adopt tangent-plane coordinates with $\Delta\alpha^\ast$ positive towards east and $\Delta\delta$ positive towards north, together with a line-of-sight axis pointing away from the observer so that positive RVs denote recession. In this convention, $\Omega$ is measured east of north; $i=0^\circ$ and $180^\circ$ correspond to face-on orbits, $i=90^\circ$ to edge-on orbits, and $i>90^\circ$ to retrograde motion in the sky projection. Because the primary reflex and relative position vectors have opposite signs (equation~(\ref{eq:reflex})), their arguments of periastron differ by $\pi$ under the same node convention. In our orbital fits, $\omega_B$ and $\omega_C$ refer to the reflex orbits and are shifted by $\pi$ when constructing the relative orbits.

Throughout our analysis, we sample the primary mass using a Gaussian prior derived from stellar isochrone modelling in the Gaia DR4 \texttt{nss\_masses} table \citep{2026arXiv261206191G}. The adopted prior is given in Table~\ref{tab:prior}. For the inner orbit, we sample the RV semi-amplitude $K_B$ and derive $M_B$ from the spectroscopic mass function,
\begin{equation}
    \frac{P_B K_B^3(1-e_B^2)^{3/2}}{2\pi G}=\frac{M_B^3\sin^3 i_B}{M_{AB}^2}.
    \label{eq:mass_function}
\end{equation}
For the outer orbit, we sample $M_C$ directly. The relative semimajor axes are calculated from Kepler's third law using the corresponding enclosed masses.

Because the companions contribute little to the optical spectrum of HD~8375 \citep{2013ApJ...771...46C}, we neglect their fluxes in the astrometric model and approximate the photocentre by the position of the primary. Under the same approximation, the predicted position of C relative to the photocentre of the unresolved inner binary in the NIRC2 images, $\boldsymbol{s}_C=(x_C,y_C)$ in mas, is
\begin{equation}
    \boldsymbol{s}_C(t)=\varpi\left[\boldsymbol{r}_{C,\perp}(t)+\frac{M_B}{M_{AB}}\boldsymbol{r}_{B,\perp}(t)\right],
    \label{eq:relative_model}
\end{equation}
where the subscript $\perp$ denotes projection onto the tangent plane, the separation vectors are in au, and the parallax $\varpi$ is in mas. This formulation accounts for the displacement of the primary from the barycentre of the inner binary.

\subsection{Gaia AL model}
\label{sec:al_model}

We model the Gaia epoch astrometry directly in AL coordinates by combining the standard five-parameter astrometric model with the orbital motion of the photocentre \citep{2026arXiv261203167H,2026arXiv261115537K}. For the $i$th CCD measurement, the predicted AL coordinate $w_i$ (in mas) is
\begin{equation}
    \begin{split}
        w_i={}&(\Delta\alpha^\ast+\mu_{\alpha^\ast}\tau_i)\sin\psi_i\\
        &+(\Delta\delta+\mu_\delta\tau_i)\cos\psi_i\\
        &+\varpi P_{{\rm AL},i}+\varpi\boldsymbol{u}_i\cdot\boldsymbol{R}_{A,\perp}(t_i),
    \end{split}
    \label{eq:al_model}
\end{equation}
where $\Delta\alpha^\ast=\Delta\alpha\cos\delta_0$ and $\Delta\delta$ are the tangent-plane position offsets relative to the reference coordinates provided with the Gaia epoch astrometry (at reference declination $\delta_0$), $\mu_{\alpha^\ast}$ and $\mu_\delta$ are the barycentric proper-motion components, $\psi_i$ is the scan position angle, and $\boldsymbol{u}_i=(\sin\psi_i,\cos\psi_i)$ is the corresponding scan direction. The AL parallax factor $P_{{\rm AL},i}$ is provided with the epoch measurements, and $\tau_i$ is measured in Julian TCB years relative to the Gaia DR4 reference epoch J2017.5. The orbital term is evaluated at the barycentric epoch $t_i$ in BJD$_{\rm TDB}$ using equation~(\ref{eq:reflex}), with $\boldsymbol{R}_{A,\perp}$ in au.

Unlike the Gaia NSS solution for HD~8375, which represents the long-period motion with acceleration and jerk terms \citep{2026arXiv261204623A}, we model both companions with Keplerian orbits. A single set of orbital parameters therefore predicts the RVs, the positions of C in the direct images, and the Gaia AL measurements. The catalogue orbital elements, parallax, and proper motions are not included as additional constraints.

\subsection{Likelihood}
\label{sec:like}

We adopt a covariance-based Gaussian log-likelihood framework to jointly model our heterogeneous RV and astrometric data sets while accounting for both white and correlated errors \citep{2015ApJ...812..128C,2017ApJ...851...56W}. For a data set of $N$ measurements with residual vector $\boldsymbol{\Delta}=\boldsymbol{d}-\boldsymbol{m}$ and covariance matrix $\boldsymbol{C}$, the log-likelihood is
\begin{equation}
    \ln\mathcal{L}=-\frac{1}{2}\left(\boldsymbol{\Delta}^{\rm T}\boldsymbol{C}^{-1}\boldsymbol{\Delta}+\ln\det\boldsymbol{C}+N\ln(2\pi)\right).
    \label{eq:cov_like}
\end{equation}
We construct separate covariance matrices for the RV, direct-imaging, and AL measurements according to their respective noise properties.

For each RV data set, we include a jitter term $s_{\rm RV}$ and a Gaussian process (GP) with a Mat\'ern-$3/2$ covariance kernel \citep{2006gpml.book.....R},
\begin{equation}
    [\boldsymbol{C}_{\rm RV}]_{ij}=(\sigma_i^2+s_{\rm RV}^2)\delta_{ij}+A_{\rm GP}^2(1+z_{ij})\exp(-z_{ij}),
    \label{eq:rv_cov}
\end{equation}
where $z_{ij}=\sqrt{3}|t_i-t_j|/\ell_{\rm GP}$, $t_i$ and $t_j$ are the RV measurement epochs, $\delta_{ij}$ is the Kronecker delta, $\sigma_i$ is the reported RV uncertainty, and $A_{\rm GP}$ and $\ell_{\rm GP}$ are the GP amplitude and correlation timescale, respectively. These noise parameters are inferred independently for each RV data set.

For the NIRC2 measurements, we augment the two-dimensional covariance matrix of each epoch $k$ with an isotropic jitter term, $\boldsymbol{C}_{{\rm NIRC2},k}=\boldsymbol{C}_{{\rm meas},k}+s_{\rm NIRC2}^2\boldsymbol{I}_2$, where $\boldsymbol{C}_{{\rm meas},k}$ is the propagated measurement covariance matrix and $\boldsymbol{I}_2$ is the $2\times2$ identity matrix. Measurement errors at different imaging epochs are assumed to be independent.

To account for correlated errors between Gaia CCD measurements within the same field-of-view transit, we adopt a block-diagonal covariance matrix with individual transit blocks given by
\begin{equation}
    \boldsymbol{C}_{{\rm AL},k}=\operatorname{diag}(\sigma_{ki}^2+s_{\rm CCD}^2)+s_{\rm tr}^2\boldsymbol{1}\boldsymbol{1}^{\rm T},
    \label{eq:block}
\end{equation}
where $\sigma_{ki}$ is the reported uncertainty of CCD measurement $i$ within transit $k$, and $\boldsymbol{1}$ is a column vector of ones whose length equals the number of CCD measurements in transit $k$. The parameters $s_{\rm CCD}$ and $s_{\rm tr}$ describe additional independent CCD-level scatter and a shared transit-level offset, respectively. Different transits are assumed to be independent.

The joint log-likelihood is
\begin{equation}
    \ln\mathcal{L}_{\rm joint}=\sum_{j=1}^{4}\ln\mathcal{L}_{{\rm RV},j}+\ln\mathcal{L}_{\rm NIRC2}+\ln\mathcal{L}_{\rm AL}.
    \label{eq:joint_likelihood}
\end{equation}
For the RV+NIRC2 fit (Section~\ref{sec:inference}), the Gaia AL term $\ln\mathcal{L}_{\rm AL}$ is omitted. We analytically marginalise over the instrument-specific RV zero points and, when Gaia AL measurements are included, the four linear astrometric parameters under flat priors. For a linear design matrix $\boldsymbol{H}$ with $p$ columns, we define $\boldsymbol{A}=\boldsymbol{H}^{\rm T}\boldsymbol{C}^{-1}\boldsymbol{H}$. The marginalised log-likelihood is then given by
\begin{equation}
    -2\ln\mathcal{L}_{\rm marg}
    =\chi^2_{\min}+\ln\det\boldsymbol{C}+\ln\det\boldsymbol{A}+(N-p)\ln(2\pi),
    \label{eq:marginal_likelihood}
\end{equation}
up to an additive constant associated with the flat priors, where $\chi^2_{\min}$ is the minimum generalised chi-square obtained by fitting the linear parameters. This expression replaces the corresponding Gaussian likelihood terms in equation~(\ref{eq:joint_likelihood}). Details of the numerical implementation are provided in Appendix~\ref{app:like}.

\subsection{Posterior inference}
\label{sec:inference}

To quantify the orbital constraints from Gaia epoch astrometry, we perform two fits: an RV+NIRC2 fit using only the RVs and Keck/NIRC2 direct-imaging positions, and a joint fit that additionally includes the Gaia AL measurements. Both fits use the same RV and direct-imaging data and adopt identical priors on the primary mass and parallax. In the joint fit, the same parallax parameter is shared by the direct-imaging and Gaia AL models.

For both orbits, we sample the eccentricity and argument of periastron through $h=\sqrt{e}\cos\omega$ and $k=\sqrt{e}\sin\omega$, and we sample the logarithm of the outer orbital period. The model parameters and their priors are summarised in Table~\ref{tab:prior}. After marginalising over the linear parameters, the RV+NIRC2 and joint fits contain 29 and 31 sampled parameters, respectively.

We sample the posterior distributions with the parallel-tempered Markov chain Monte Carlo (PT-MCMC) algorithm implemented in \texttt{ptemcee} \citep{2016MNRAS.455.1919V}. Likelihood evaluations, including the orbital calculations and covariance matrix operations, are accelerated on a graphics processing unit using \texttt{CuPy} \citep{cupy_learningsys2017}. For the joint fit, we use 12 temperatures, 120 walkers per temperature, and 50,000 steps per walker, retaining 300,000 cold-chain samples after burn-in and thinning. The RV+NIRC2 fit uses the same number of temperatures and steps with 162 walkers per temperature, yielding 202,500 retained samples. We assess convergence from the parameter traces, integrated autocorrelation times, split $\hat{R}$ statistics, and effective sample sizes. Across the 31 sampled parameters of the joint fit, the split $\hat{R}$ values range from 1.0004 to 1.0055 and the effective sample sizes from $1.03\times10^5$ to $1.63\times10^5$, indicating well-mixed chains.

For each posterior sample, we calculate the inner companion mass $M_B$, relative semimajor axes, and mutual inclination $\Phi$, given by
\begin{equation}
    \cos\Phi=\cos i_B\cos i_C+\sin i_B\sin i_C\cos(\Omega_B-\Omega_C).
    \label{eq:mutual_inclination}
\end{equation}
We report the median and the 16th and 84th percentiles of each marginal posterior distribution. Samples from the joint posterior are further used to predict the Hipparcos--Gaia proper-motion anomalies and investigate the secular dynamics of the system.

\begin{table*}
\caption{Model parameters and adopted priors.}
\label{tab:prior}
\centering
\small
\renewcommand{\arraystretch}{1.09}
\begin{tabular*}{\linewidth}{@{\extracolsep{\fill}}lll@{}}
\hline
Parameter & Description & Prior \\
\hline
\multicolumn{3}{l}{\textit{Orbital parameters}} \\[2pt]
$M_A$ ($M_\odot$) & Primary mass & $\mathcal{N}(1.5196198,0.0444232^2)$, $M_A>0$ \\
$P_B$ (d) & Inner orbital period & $\mathcal{U}(10,300)$ \\
$P_C$ (d) & Outer orbital period & $\mathcal{LU}(10^3,1.2\times10^5)$ \\
$T_{{\rm p},B}-2450000$ (d) & Inner periastron epoch & $\mathcal{U}(5000,6000)$ \\
$T_{{\rm p},C}-2450000$ (d) & Outer periastron epoch & $\mathcal{U}(5000,130000)$ \\
$h_{B/C},k_{B/C}$ & Eccentricity parameterisation & $e\sim{\rm Beta}(0.867,3.03)$, $0<e<0.99$; $\omega\sim\mathcal{U}(0,360^\circ)$ \\
$K_B$ ($\mathrm{m\,s^{-1}}$) & Inner RV semi-amplitude & $\mathcal{LU}(0.1,10^4)$ \\
$M_C$ ($M_{\mathrm{Jup}}$) & Outer companion mass & $\mathcal{LU}(10,1000)$ \\
$i_B$ (deg) & Inner orbital inclination & $p(i)\propto\sin i$, $0.1^\circ<i<179.9^\circ$ \\
$i_C$ (deg) & Outer orbital inclination & $p(i)\propto\sin i$, $90^\circ<i<180^\circ$ \\
$\Omega_{B/C}$ (deg) & Longitude of ascending node & $\mathcal{U}(0,360)$ \\
\hline
\multicolumn{3}{l}{\textit{Noise parameters}} \\[2pt]
$s_{{\rm RV},1-3}$ ($\mathrm{m\,s^{-1}}$) & Ground-based RV jitters & $p(s)\propto(s+s_0)^{-1}$, $0<s\leq60$ \\
$s_{{\rm RV},4}$ ($\mathrm{m\,s^{-1}}$) & Gaia RVS jitter & $p(s)\propto(s+s_0)^{-1}$, $0<s\leq2000$ \\
$A_{{\rm GP},j}$ ($\mathrm{m\,s^{-1}}$) & GP amplitude & $\mathcal{N}^{+}(0,20^2)$ \\
$\ell_{{\rm GP},j}$ (d) & GP correlation timescale & $\mathcal{LU}(0.1,1000)$ \\
$s_{\rm NIRC2}$ (mas) & Direct-imaging positional jitter & $\mathcal{N}^{+}(0,1^2)$ \\
$s_{\rm CCD}$ (mas) & CCD jitter & $\mathcal{T}^{+}(3,\tilde{\sigma}_{\rm AL})$ \\
$s_{\rm tr}$ (mas) & Transit jitter & $\mathcal{T}^{+}(3,\tilde{\sigma}_{\rm AL})$ \\
\hline
\multicolumn{3}{l}{\textit{Astrometric parameters}} \\[2pt]
$\varpi$ (mas) & Parallax & $\ln(\varpi/{\rm mas})\sim\mathcal{N}(\ln20,1^2)$ \\
\hline
\multicolumn{3}{l}{\textit{Marginalised parameters}} \\[2pt]
$\gamma_j$ ($\mathrm{m\,s^{-1}}$) & RV zero point & Flat \\
$\Delta\alpha^\ast,\Delta\delta$ (mas) & Position offsets & Flat \\
$\mu_{\alpha^\ast},\mu_\delta$ ($\mathrm{mas\,yr^{-1}}$) & Barycentric proper motion & Flat \\
\hline
\end{tabular*}
\par\smallskip
\begin{minipage}{\linewidth}
    \small
    \textit{Notes.} Subscripts B and C denote the inner and outer orbits, respectively, and $j=1,2,3,4$ indexes the Hamilton (CLS), Hamilton (TRENDS), post-2004 HIRES, and Gaia RVS data sets. Periastron epochs are given in BJD$_{\rm TDB}$, and the eccentricity parameters are defined as $h=\sqrt{e}\cos\omega$ and $k=\sqrt{e}\sin\omega$, with the eccentricity prior adopted from \citet{2013MNRAS.434L..51K}. The symbols $\mathcal{U}$, $\mathcal{LU}$, $\mathcal{N}$, $\mathcal{N}^{+}$, and $\mathcal{T}^{+}$ denote uniform, log-uniform, normal, half-normal, and half-Student-$t$ distributions, respectively, where the two arguments of $\mathcal{T}^{+}$ specify the degrees of freedom and scale. Each of the four RV data sets adopts an independent jitter prior with $s_0=0.5\,\mathrm{m\,s^{-1}}$, and $\tilde{\sigma}_{\rm AL}\simeq0.096$\,mas is the median formal uncertainty of the selected Gaia CCD measurements. Both fits adopt identical priors on the primary mass and parallax and neglect companion fluxes.
\end{minipage}
\end{table*}

\section{Results}
\label{sec:results}

\subsection{Joint orbital fit}
\label{sec:joint_fit}

The joint orbital solution reproduces the observed RVs, the positions of C measured from the NIRC2 images, and the Gaia AL measurements. The fitted orbital parameters and derived physical quantities are summarised in Table~\ref{tab:orbits}, alongside those from the RV+NIRC2 fit for comparison.

\begin{figure*}
    \centering
    \includegraphics[width=.79\textwidth]{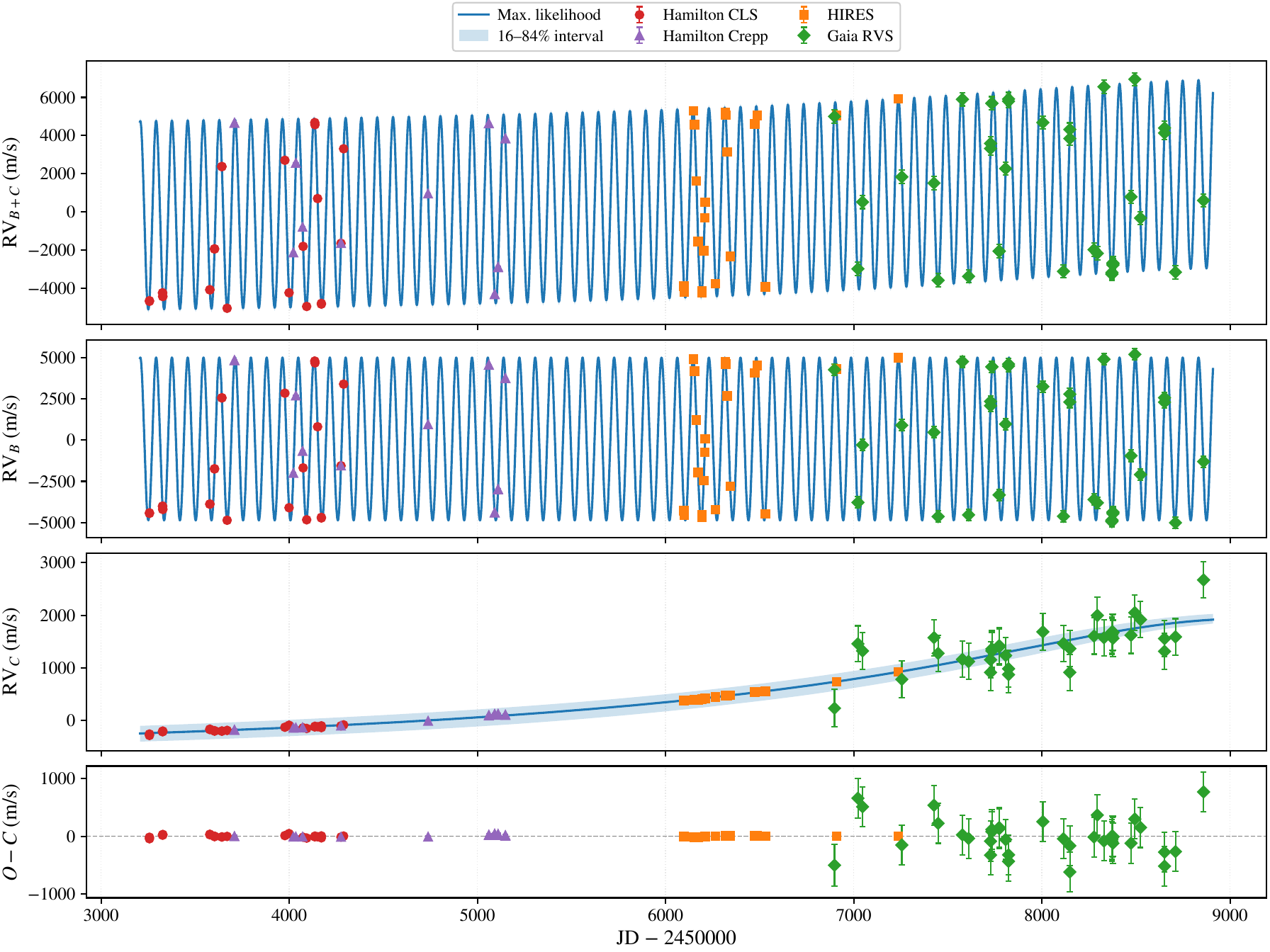}
    \caption{Radial-velocity time series of HD~8375. The panels show the joint orbital solution, the individual contributions of the inner and outer orbits, and the residuals. The model curves correspond to the highest-likelihood posterior sample.}
    \label{fig:rv_time}
\end{figure*}

\begin{figure*}
    \centering
    \includegraphics[width=.79\textwidth]{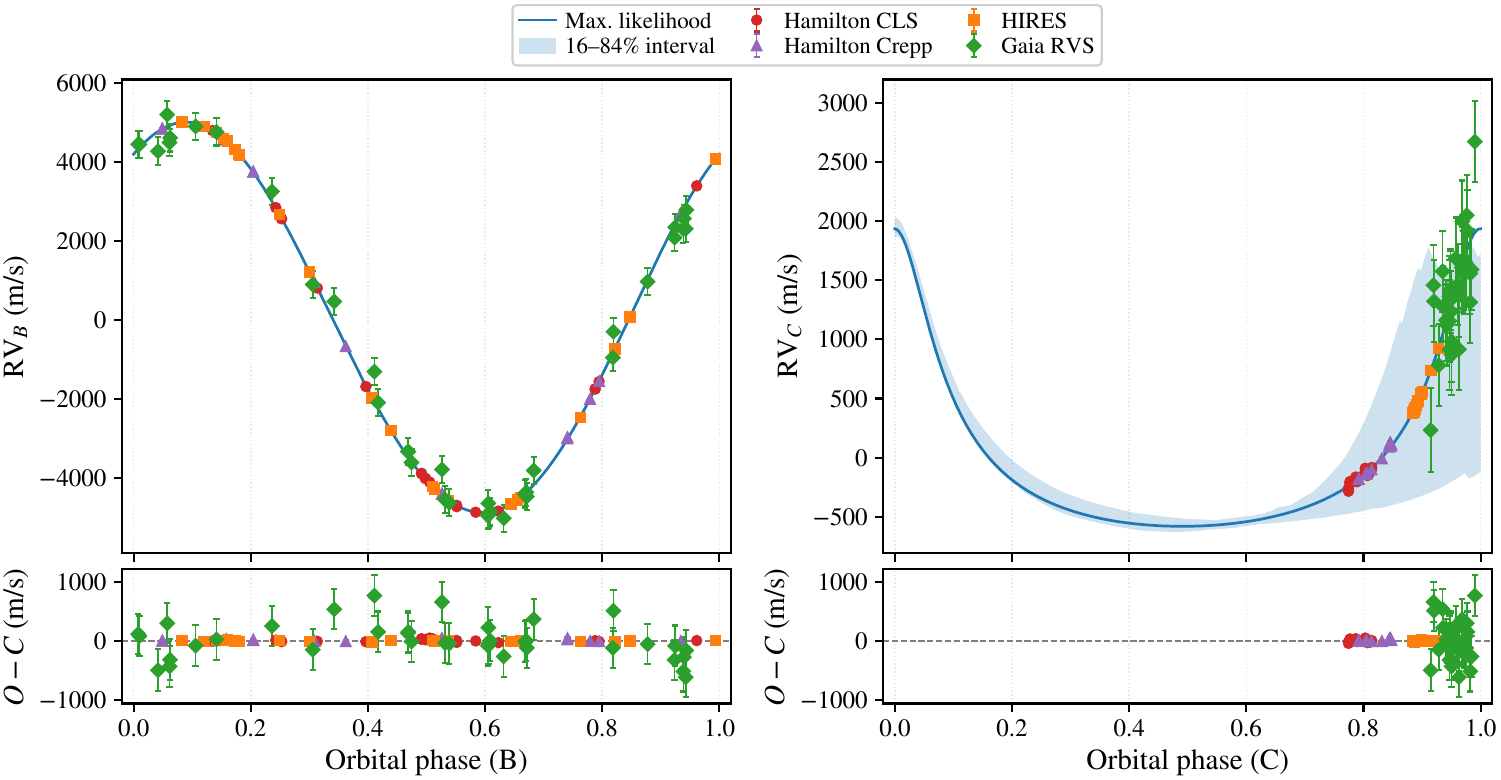}
    \caption{Phase-folded RVs of HD~8375 for the inner and outer orbits. For each orbit, the contribution of the other orbit and the RV zero points have been subtracted. The model curves correspond to the highest-likelihood posterior sample. The observations cover only a fraction of the outer orbital period.}
    \label{fig:rv_phase}
\end{figure*}

Figures~\ref{fig:rv_time} and \ref{fig:rv_phase} show the RV measurements and the corresponding contributions of the inner and outer orbits. The short-period RV variations induced by B are well resolved, while the long-term trend traces only a fraction of the outer orbit. Evaluated at the highest-likelihood posterior sample, the root-mean-square (RMS) residuals are $21.7\,\mathrm{m\,s^{-1}}$ for Hamilton (CLS), $21.3\,\mathrm{m\,s^{-1}}$ for Hamilton (TRENDS), $8.9\,\mathrm{m\,s^{-1}}$ for HIRES, and $309\,\mathrm{m\,s^{-1}}$ for Gaia RVS. The larger scatter of the Gaia RVS measurements is accommodated by an additional white-noise jitter of $276^{+45}_{-39}\,\mathrm{m\,s^{-1}}$. When whitened by the Cholesky factor of each RV covariance matrix, the residuals have an RMS close to unity across all four data sets (0.88--1.12), indicating that the adopted covariance models capture the residual scatter.

\begin{figure}
    \centering
    \includegraphics[width=\columnwidth]{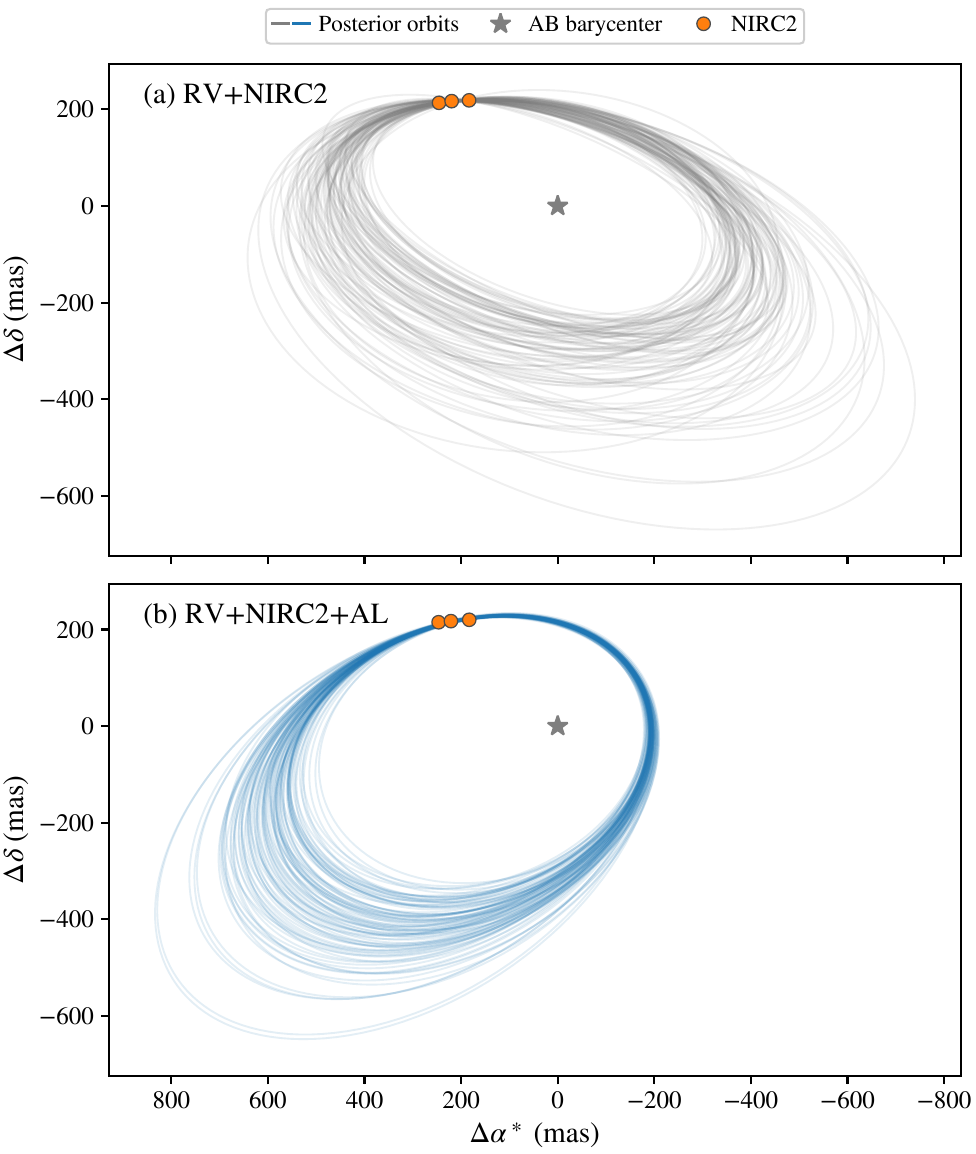}
    \caption{Comparison of the sky-plane outer orbits of HD~8375~C inferred from the (a)~RV+NIRC2 and (b)~RV+NIRC2+AL fits. Grey and blue curves show 100 random posterior draws of the orbit of C relative to the AB barycentre (grey star), and orange circles mark the three Keck/NIRC2 measurements corrected for the inner reflex motion of A using the joint-fit solution (uncertainties are smaller than the symbol size). North is up and east is to the left.}
    \label{fig:imaging}
\end{figure}

The NIRC2 measurements constrain the projected motion of C over a short orbital arc (Fig.~\ref{fig:imaging}). Evaluated at the same highest-likelihood sample and accounting for both the measurement covariance and the additional positional jitter of the NIRC2 measurements, the Mahalanobis distances between the observed and predicted positions are 2.50, 1.19, and 1.43 in chronological order, with the largest residual occurring at the first imaging epoch.

\begin{figure*}
    \centering
    \includegraphics[width=.81\textwidth]{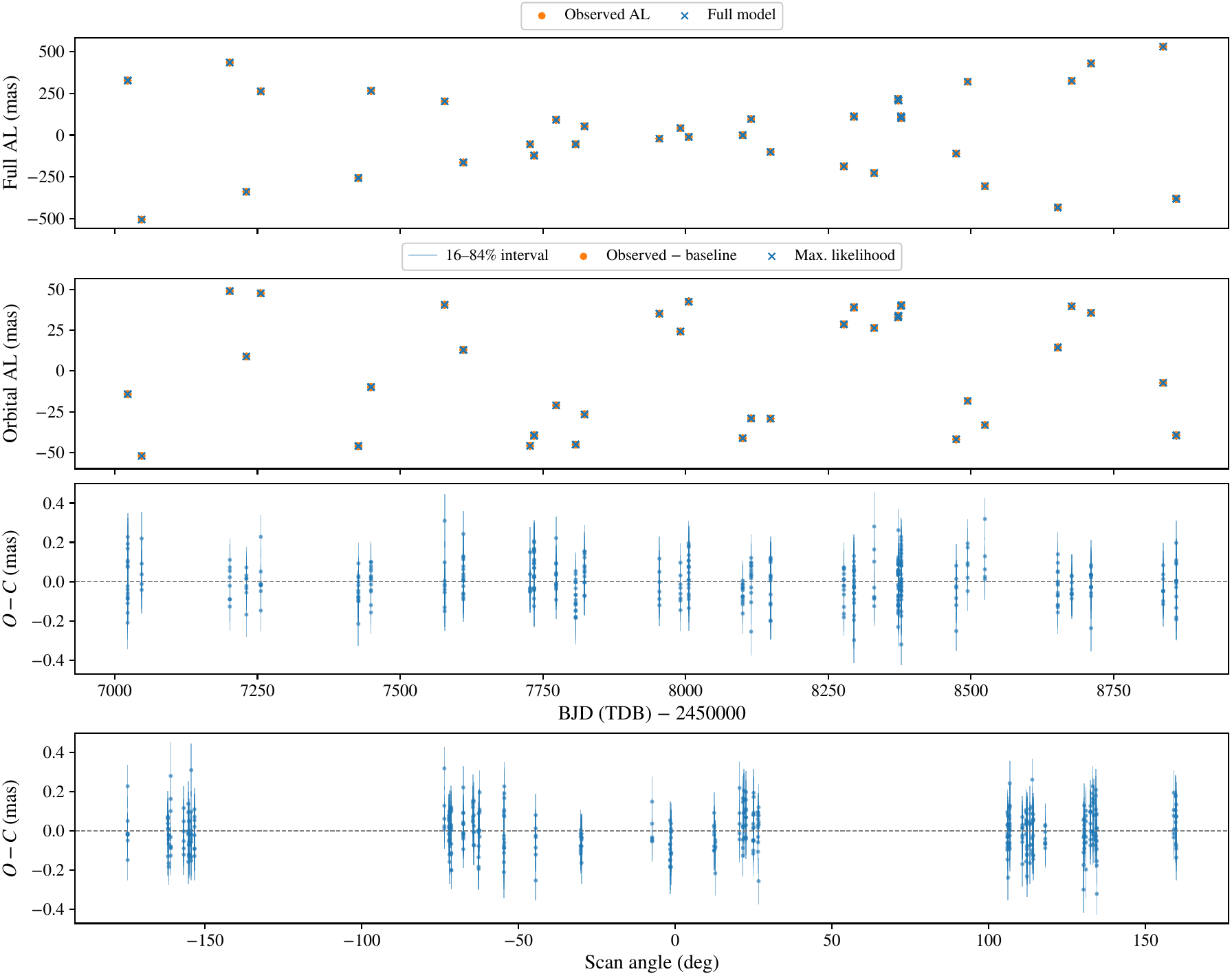}
    \caption{Gaia DR4 along-scan astrometry of HD~8375. From top to bottom: observed and predicted AL coordinates, orbital displacements after subtraction of the five-parameter astrometric model, and residuals as a function of observing epoch and scan position angle. The intervals in the orbital panel represent the 16th--84th percentiles of the predicted orbital displacement. The predicted AL coordinates and residuals correspond to the highest-likelihood posterior sample.}
    \label{fig:al}
\end{figure*}

Figure~\ref{fig:al} presents the joint fit to the Gaia epoch astrometry. After subtraction of the position, proper-motion, and parallax terms, the AL measurements trace the projected reflex motion induced by both companions. For the same highest-likelihood sample, the RMS residual across the 429 CCD measurements is 0.102\,mas, comparable to the median formal uncertainty of 0.096\,mas, and decreases to 0.055\,mas when computed from the mean residual within each of the 61 transits. The posterior medians of the additional CCD- and transit-level scatter are 0.011 and 0.042\,mas, respectively.

\subsection{Orbital constraints}
\label{sec:orbital_constraints}

\begin{figure*}
    \centering
    \includegraphics[width=.91\textwidth]{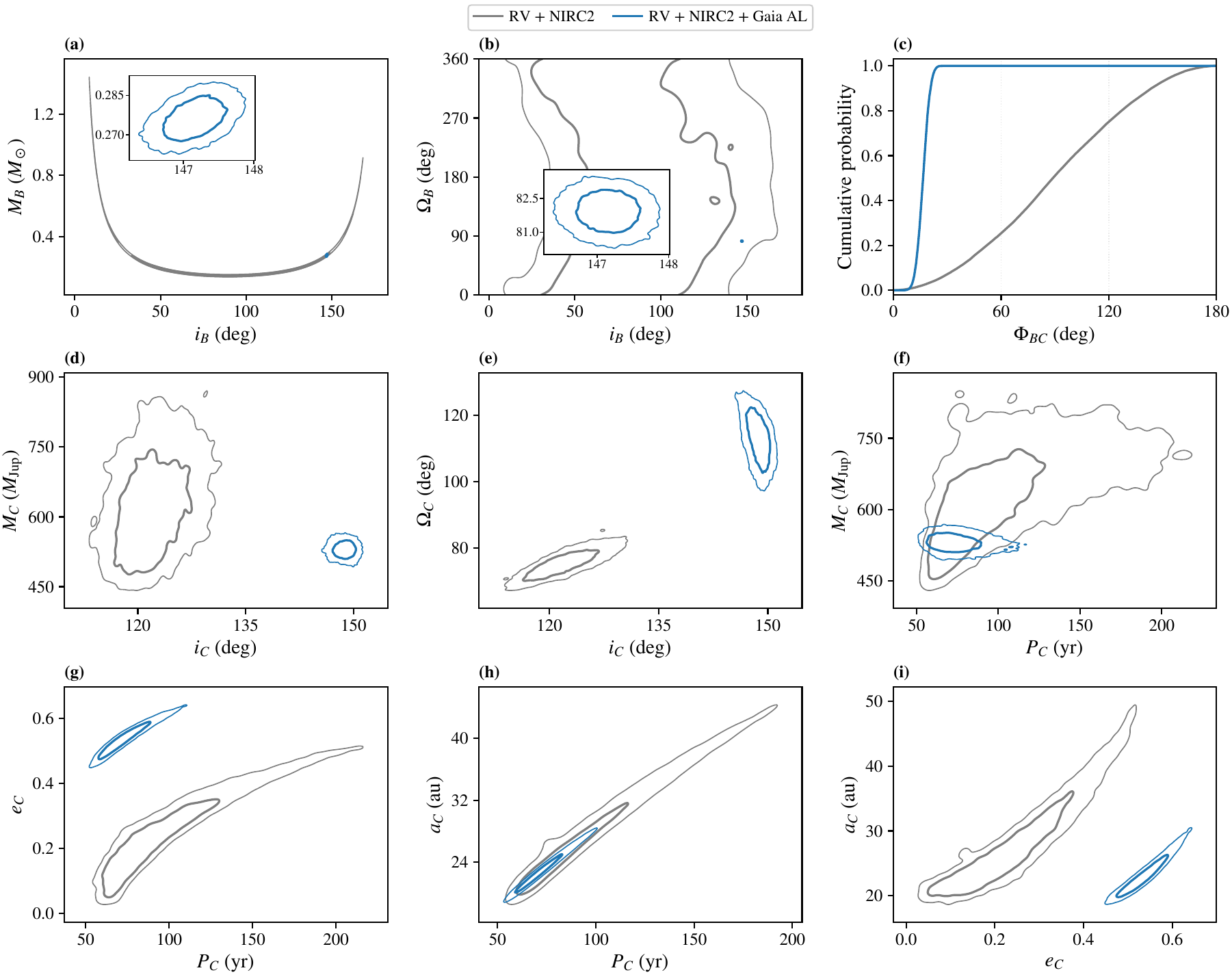}
    \caption{Comparison of the orbital posterior distributions obtained with (blue) and without (grey) Gaia AL astrometry. Thick and thin contours enclose approximately 68\% and 95\% of the two-dimensional posterior probability, respectively. The insets highlight the constraints on the inner orbit from the joint fit. The cumulative distributions of the mutual inclination $\Phi$ are calculated from the paired inner and outer orbital parameters of each posterior sample.}
    \label{fig:posterior}
\end{figure*}

Figure~\ref{fig:posterior} compares the posterior distributions obtained with and without Gaia AL astrometry. The inner orbital period and eccentricity are already tightly constrained by the RVs, and their posteriors remain similar in both fits. The principal differences lie in the constraints on the orbital orientations and dynamical masses.

For the inner companion B, the RV+NIRC2 fit provides only weak constraints on the orbital inclination and longitude of the ascending node. Consequently, its dynamical mass remains poorly determined owing to the mass--inclination degeneracy inherent in spectroscopic binary orbits. The joint fit constrains the inclination to $i_B=147.15\pm0.29^\circ$ and the longitude of the ascending node to $\Omega_B=81.93^{+0.62}_{-0.63}{}^\circ$, yielding a dynamical mass of $M_B=0.2761^{+0.0056}_{-0.0054}\,M_\odot$.

The orbit of C also changes considerably (Fig.~\ref{fig:imaging}). Without Gaia AL astrometry, the short NIRC2 arc permits a broad family of less eccentric sky-plane trajectories (Fig.~\ref{fig:imaging}a). Including AL astrometry favours a shorter orbital period, $P_C=72.4^{+13.0}_{-9.5}$\,yr, and a higher eccentricity, $e_C=0.536^{+0.042}_{-0.038}$, compared with median values of 87.7\,yr and 0.230 without AL astrometry. The relative semimajor axis decreases from 26.2 to 22.9\,au, and its dynamical mass decreases from 0.587 to $0.505^{+0.013}_{-0.012}\,M_\odot$. The joint fit also yields a substantially different orbital orientation, with $i_C=148.8^{+1.0}_{-1.1}\,^\circ$ and $\Omega_C=113.2^{+5.9}_{-6.5}\,^\circ$. Although the inclination is more tightly constrained, the marginal posterior of $\Omega_C$ is broader than that obtained from the RV+NIRC2 fit. In the sky projection (Fig.~\ref{fig:imaging}b), the joint solution rotates the projected ellipse relative to the RV+NIRC2 fit and tightly constrains the trajectory along the imaging arc and through periastron, with most of the remaining spread confined to the apastron side to the southeast. The joint fit also yields a parallax of $\varpi=18.012\pm0.015$\,mas ($d=55.520^{+0.045}_{-0.046}$\,pc; Table~\ref{tab:orbits}).

\begin{table*}
\caption{Orbital parameters and derived quantities of HD~8375.}
\label{tab:orbits}
\centering
\small
\renewcommand{\arraystretch}{1.28}
\begin{tabular*}{\linewidth}{@{\extracolsep{\fill}}lcc@{}}
\hline
Parameter & RV+NIRC2 & RV+NIRC2+AL \\
\hline
\multicolumn{3}{l}{\textit{Inner orbit (B)}} \\[2pt]
$P_B$ (d) & $83.94249^{+0.00055}_{-0.00058}$ & $83.94227^{+0.00057}_{-0.00060}$ \\
$T_{{\rm p},B}$ ($\mathrm{BJD}_{\rm TDB}-2450000$) & $5886.812^{+0.316}_{-0.333}$ & $5886.972^{+0.263}_{-0.293}$ \\
$e_B$ & $0.01746^{+0.00054}_{-0.00049}$ & $0.01697^{+0.00049}_{-0.00041}$ \\
$\omega_B$ (deg) & $325.36^{+1.35}_{-1.42}$ & $326.03^{+1.13}_{-1.25}$ \\
$i_B$ (deg) & \ldots & $147.15\pm0.29$ \\
$\Omega_B$ (deg) & \ldots & $81.93^{+0.62}_{-0.63}$ \\
$K_B$ ($\mathrm{km\,s^{-1}}$) & $4.9418^{+0.0023}_{-0.0024}$ & $4.9416^{+0.0020}_{-0.0025}$ \\
$M_B$ ($M_\odot$) & $\geq 0.1427$\textsuperscript{a} & $0.2761^{+0.0056}_{-0.0054}$ \\
$a_B$ (au) & $0.4478^{+0.0084}_{-0.0054}$ & $0.45550^{+0.00416}_{-0.00399}$ \\
$a_{0,B}$ (mas) & \ldots & $1.266\pm0.010$ \\
\hline
\multicolumn{3}{l}{\textit{Outer orbit (C)}} \\[2pt]
$P_C$ (yr) & $87.7^{+39.4}_{-18.6}$ & $72.4^{+13.0}_{-9.5}$ \\
$T_{{\rm p},C}$ ($\mathrm{BJD}_{\rm TDB}-2450000$) & $9160^{+1060}_{-1235}$ & $9101^{+79}_{-82}$ \\
$e_C$ & $0.230^{+0.124}_{-0.101}$ & $0.536^{+0.042}_{-0.038}$ \\
$\omega_C$ (deg) & $284.41^{+22.13}_{-22.19}$ & $358.60^{+3.42}_{-3.94}$ \\
$i_C$ (deg) & $121.8^{+3.6}_{-3.1}$ & $148.8^{+1.0}_{-1.1}$ \\
$\Omega_C$ (deg) & $75.1^{+3.3}_{-3.0}$ & $113.2^{+5.9}_{-6.5}$ \\
$K_C$ ($\mathrm{km\,s^{-1}}$) & $1.939^{+0.119}_{-0.113}$ & $1.275^{+0.043}_{-0.040}$ \\
$M_C$ ($M_\odot$) & $0.587^{+0.093}_{-0.077}$ & $0.505^{+0.013}_{-0.012}$ \\
$a_C$ (au) & $26.2^{+7.6}_{-4.2}$ & $22.9^{+2.6}_{-2.0}$ \\
\hline
\multicolumn{3}{l}{\textit{System properties}} \\[2pt]
$\varpi$ (mas) & $17.785^{+1.433}_{-1.405}$ & $18.012\pm0.015$ \\
$d$ (pc) & $56.227^{+4.823}_{-4.194}$ & $55.520^{+0.045}_{-0.046}$ \\
$\Phi$ (deg) & \ldots & $16.5^{+3.2}_{-3.4}$ \\
$\mu_{\alpha^\ast}$ ($\mathrm{mas\,yr^{-1}}$) & \ldots & $233.04^{+0.28}_{-0.29}$ \\
$\mu_\delta$ ($\mathrm{mas\,yr^{-1}}$) & \ldots & $121.42^{+0.16}_{-0.18}$ \\
\hline
\end{tabular*}
\par\smallskip
\begin{minipage}{\linewidth}
    \small
    \textit{Notes.} Reported values give the posterior medians, with lower and upper uncertainties corresponding to the 16th and 84th percentiles. The arguments of periastron $\omega_B$ and $\omega_C$ refer to the reflex orbits (Section~\ref{sec:orbit}), and $a_B$ and $a_C$ refer to the relative orbits in Jacobi coordinates. The quantity $a_{0,B}$ denotes the angular semimajor axis of the primary's reflex motion induced by B assuming negligible companion fluxes, and $K_C$ is the RV semi-amplitude of the AB barycentre. Both fits include Gaia RVS measurements. Barycentric proper motions (at the Gaia DR4 reference epoch J2017.5 TCB) are reconstructed by drawing once from the four-dimensional conditional Gaussian posterior of the marginalised linear astrometric parameters for each joint posterior sample, thereby capturing both sample-to-sample variation and conditional covariance. Ellipses (\ldots) indicate parameters that are not included in or not constrained by the RV+NIRC2 fit.

    \textsuperscript{a} Only the minimum mass derived from the spectroscopic mass function at $i_B=90^\circ$ is reported, as the mass posterior of B in the RV+NIRC2 fit depends strongly on the adopted inclination prior.
\end{minipage}
\end{table*}

\subsection{Orbital architecture}
\label{sec:architecture}

The three-dimensional orbital architecture of HD~8375 is characterised by the mutual inclination $\Phi$, calculated from the orbital inclinations and longitudes of the ascending node using equation~(\ref{eq:mutual_inclination}). Without Gaia AL astrometry, the mutual inclination is poorly constrained, with a central 68\% credible interval of $45.8^\circ$--$133.3^\circ$. The joint fit yields a much narrower distribution with $\Phi=16.5^{+3.2}_{-3.4}\,^\circ$ (Fig.~\ref{fig:posterior}).

\begin{figure*}
    \centering
    \includegraphics[width=0.45\textwidth]{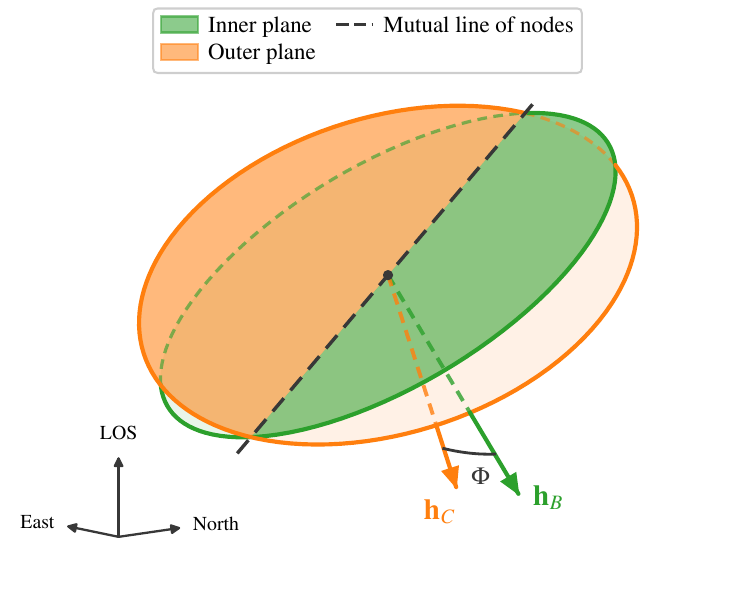}
    \includegraphics[width=0.45\textwidth]{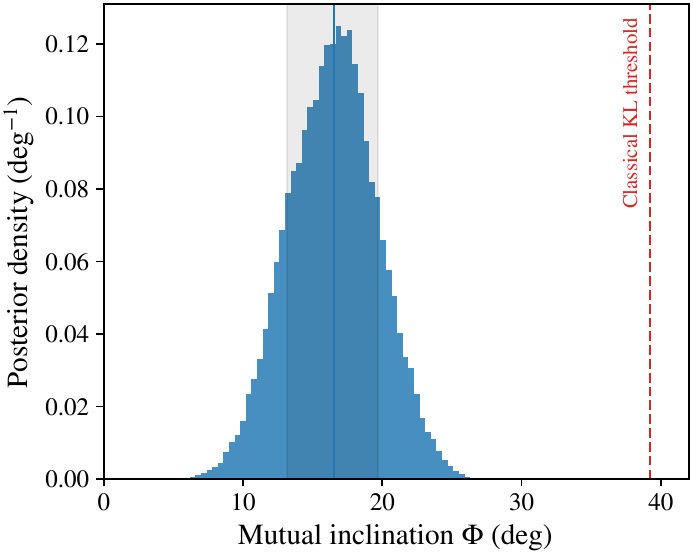}
    \caption{Left: Three-dimensional orbital architecture of HD~8375. The orientations of the inner and outer orbital planes correspond to a representative joint posterior sample close to the median mutual inclination. For visual clarity, the two orbital planes are represented by circular discs of equal radius centred at a common origin. The arrows indicate the orbital angular momentum vectors. Right: The mutual inclination distribution is calculated from the full joint posterior.}
    \label{fig:geometry}
\end{figure*}

Both orbits in the joint solution are retrograde in the adopted sky-plane convention and have similar inclinations to the line of sight. Their orbital planes nevertheless remain misaligned owing to the difference of approximately $31^\circ$ between their ascending nodes. Figure~\ref{fig:geometry} illustrates the resulting three-dimensional configuration and the relative orientation of the orbital angular momentum vectors.

HD~8375 is therefore a mildly misaligned hierarchical triple rather than a highly mutually inclined system. The implications of this configuration for the long-term secular dynamics are examined in Section~\ref{sec:secular}.

\section{Discussion}
\label{sec:discussion}

\subsection{Comparison with previous studies}
\label{sec:comparison}

Table~\ref{tab:previous} compares our joint orbital solution with previous constraints from direct imaging, RVs, and the Gaia DR4 NSS catalogue. The Gaia astrometric solution for HD~8375 adopts a single-Keplerian model supplemented by acceleration and jerk terms (\texttt{OrbitalAlternativeJerk}; \citealt{2026arXiv261202820S}), whereas the spectroscopic solution models the inner binary with an SB1 model \citep{2026arXiv261207386D}. Both solutions recover the approximately 84-day period of the inner orbit.

\begin{table*}
\caption{Comparison with previous constraints on HD~8375.}
\label{tab:previous}
\centering
\small
\renewcommand{\arraystretch}{1.28}
\begin{tabular*}{\linewidth}{@{\extracolsep{\fill}}lccc@{}}
\hline
Parameter & Previous constraint & Source & This work \\
\hline
\multicolumn{4}{l}{\textit{Inner orbit (B)}} \\[2pt]
$P_B$ (d) & $83.9225\pm0.0372$ & Gaia astrom. & $83.94227^{+0.00057}_{-0.00060}$ \\
          & $83.9913\pm0.0461$ & Gaia SB1 & \\
$e_B$ & $0.085\pm0.020$ & Gaia astrom. & $0.01697^{+0.00049}_{-0.00041}$ \\
      & $0.012\pm0.023$ & Gaia SB1 & \\
$i_B$ (deg) & $149.1\pm1.7$ & Gaia astrom. & $147.15\pm0.29$ \\
$\Omega_B$ (deg) & $81.1\pm4.7$ & Gaia astrom. & $81.93^{+0.62}_{-0.63}$ \\
$a_{0,B}$ (mas) & $1.260\pm0.015$ & Gaia astrom. & $1.266\pm0.010$ \\
$K_B$ ($\mathrm{km\,s^{-1}}$) & $4.756\pm0.092$ & Gaia SB1 & $4.9416^{+0.0020}_{-0.0025}$ \\
$M_B$ ($M_\odot$) & $0.282^{+0.019}_{-0.017}$ & Gaia NSS masses & $0.2761^{+0.0056}_{-0.0054}$ \\
\hline
\multicolumn{4}{l}{\textit{Outer orbit (C)}} \\[2pt]
$M_C$ ($M_\odot$) & $\geq0.297$ & \citet{2013ApJ...771...46C} & $0.505^{+0.013}_{-0.012}$ \\
\hline
\end{tabular*}
\par\smallskip
\begin{minipage}{\linewidth}
    \small
    \textit{Notes.} The Gaia astrometric and spectroscopic parameters are taken from the DR4 \texttt{OrbitalAlternativeJerk} and \texttt{SB1} solutions, respectively \citep{2026arXiv261202820S,2026arXiv261207386D}, and the Gaia mass estimate is from the \texttt{nss\_masses} table. The earlier lower mass limit for C was derived from direct imaging and the observed RV acceleration. Values from this work correspond to the joint orbital posterior, with uncertainties given by the 16th and 84th percentiles relative to the median.
\end{minipage}
\end{table*}

Our inclination for B agrees with the Gaia astrometric solution. By contrast, our eccentricity is much lower than the catalogue astrometric value, while remaining consistent with the Gaia SB1 solution. The RV semi-amplitude from our joint fit is slightly larger than the catalogue SB1 value. These differences may reflect the additional ground-based RVs, the treatment of correlated residuals, and the different descriptions of the outer companion's motion.

The dynamical mass of B obtained in this work, $M_B=0.2761^{+0.0056}_{-0.0054}\,M_\odot$, agrees with the Gaia NSS estimate of $0.282^{+0.019}_{-0.017}\,M_\odot$, with a smaller formal uncertainty owing to the combined orbital constraints. Note that both estimates rely on Gaia data and the same primary-mass scale, so they are not independent.

The tertiary companion was directly detected by \citet{2013ApJ...771...46C}, who established a dynamical lower mass limit of $0.297\,M_\odot$ from the projected separation and RV acceleration. Our joint solution determines its dynamical mass to be $M_C=0.505^{+0.013}_{-0.012}\,M_\odot$, while also constraining its orbital period, eccentricity, and orientation. Unlike the polynomial description of the long-term astrometric motion in the Gaia catalogue, our double-Keplerian model explicitly links the observed RV and astrometric accelerations to the physical orbit of C.

This comparison also highlights several practical considerations for multi-companion modelling with Gaia DR4 epoch astrometry. First, fitting a physical double-Keplerian model directly to the AL measurements avoids the elevated inner eccentricity ($e_B=0.085\pm0.020$) found in the single-Keplerian plus jerk catalogue solution while tying the long-term curvature to a physical outer orbit. Second, the marked shift in the outer orbit upon adding Gaia AL astrometry, including a broader marginal posterior for $\Omega_C$ despite tighter constraints on $i_C$, $e_C$, and $M_C$, shows that short-arc direct imaging combined with RVs can yield biased outer orbits with artificially narrow angle posteriors. Third, the excess astrometric scatter is dominated by correlated transit-level offsets ($s_{\rm tr}=0.042$\,mas) rather than independent CCD-level scatter ($s_{\rm CCD}=0.011$\,mas), showing that intra-transit covariances should be modelled explicitly when fitting DR4 epoch data.

\subsection{Hipparcos--Gaia consistency}
\label{sec:hgca}

The long temporal baseline between Hipparcos and Gaia provides an additional check on the orbital motion of HD~8375. We compare the proper-motion anomalies predicted by the joint orbital posterior with those from the EDR3 edition of the HGCA (\citealt{2021ApJS..254...42B}); the HGCA measurements are not included in the orbital likelihood.

To account for the finite observing windows of both missions, we reconstruct the astrometric response for 3000 random samples from the joint posterior, following an approach similar to that of \citet{2021AJ....162..230B}. For each sample, the predicted photocentre motion is projected onto the scan directions and fitted with a five-parameter astrometric model within each mission window. We use 92 scans from the Hipparcos new reduction \citep{2007A&A...474..653V} and 31 predicted Gaia EDR3 transits from the Gaia Observation Forecast Tool (GOST, \url{https://gaia.esac.esa.int/gost/}), adopting equal weights for the latter. The long-baseline proper motion is calculated from the difference between the fitted positions at the respective astrometric reference epochs, and the predicted proper-motion anomalies are obtained by subtracting it from the mission-specific proper motions.

\begin{figure}
    \centering
    \includegraphics[width=\columnwidth]{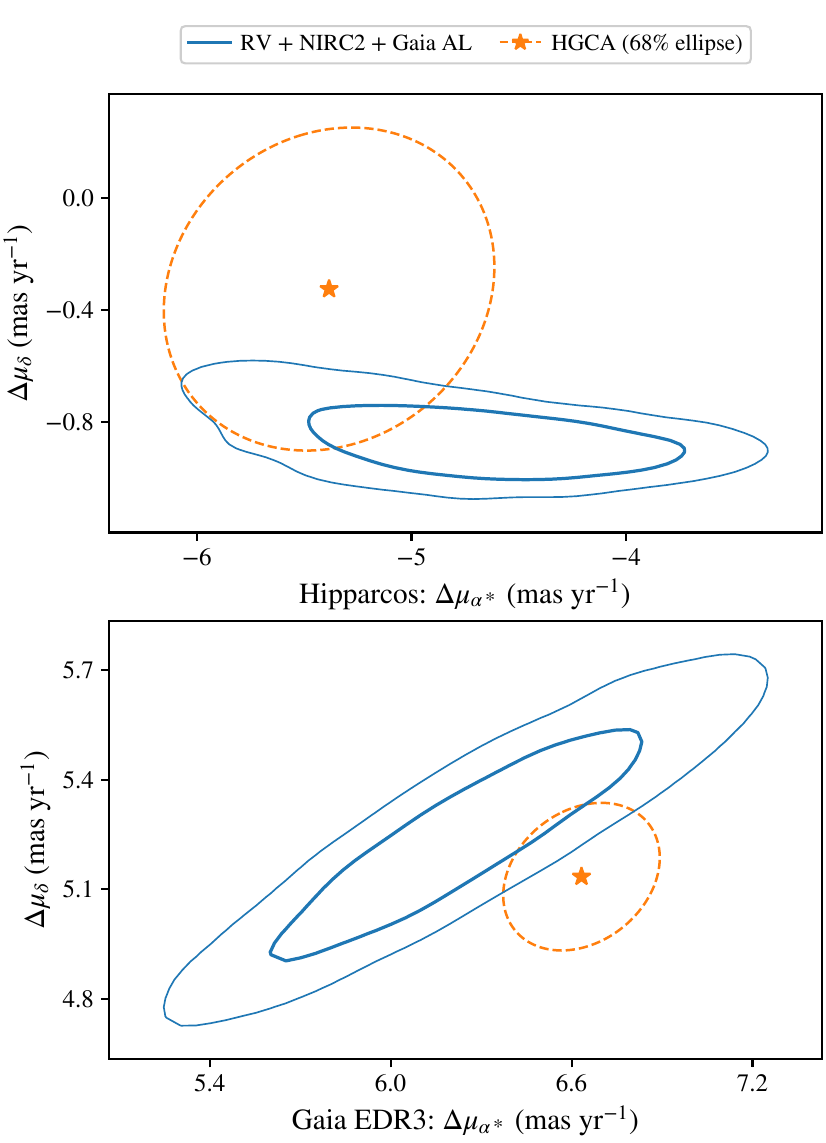}
    \caption{Predicted Hipparcos (top) and Gaia EDR3 (bottom) proper-motion anomalies from the joint orbital posterior. Thick and thin blue contours enclose 68\% and 95\% of the predicted distributions, respectively, while orange stars and dashed ellipses show the HGCA measurements and their 68\% two-dimensional uncertainty regions. The HGCA measurements are not included in the orbital fit.}
    \label{fig:hgca}
\end{figure}

Figure~\ref{fig:hgca} compares the predicted proper-motion anomalies with the HGCA measurements. At the Gaia epoch, the predicted declination component ($5.248^{+0.241}_{-0.249}\,\mathrm{mas\,yr^{-1}}$) agrees with the measured value of $5.135\pm0.134\,\mathrm{mas\,yr^{-1}}$, and the right-ascension component is likewise consistent within its marginal uncertainty, with an offset in the two-dimensional plane. At the Hipparcos epoch, the predicted declination anomaly ($-0.870^{+0.103}_{-0.079}\,\mathrm{mas\,yr^{-1}}$) lies below the measured value of $-0.324\pm0.382\,\mathrm{mas\,yr^{-1}}$.

Overall, the predicted distributions overlap the HGCA uncertainty regions at both epochs. The remaining offsets may reflect uncertainties in the outer orbit and the approximate reconstruction of the mission astrometric responses, particularly our use of predicted, equally weighted scans for Gaia EDR3. Given the partial overlap between the Gaia EDR3 and DR4 observing windows, this comparison provides a consistency check rather than an independent test.

\subsection{Architectural context}
\label{sec:context}

\begin{figure}
    \centering
    \includegraphics[width=\columnwidth]{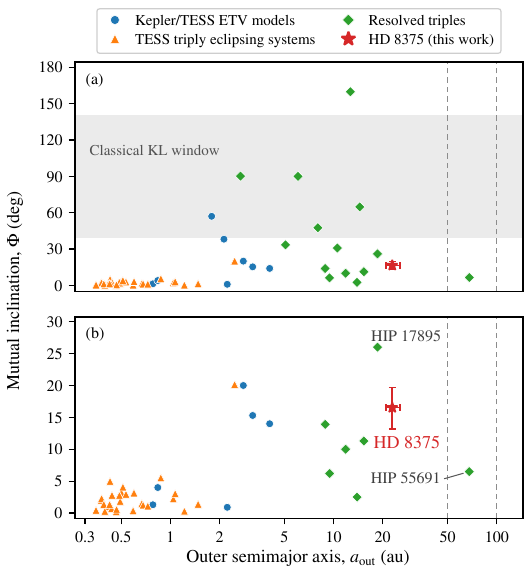}
    \caption{Mutual inclination $\Phi$ versus outer semimajor axis $a_{\rm out}$ for HD~8375 and 50 comparison triples, showing (a)~the full range ($0^\circ\leq\Phi\leq180^\circ$) and (b)~an enlarged view of $\Phi\leq30^\circ$. Blue circles show Kepler/TESS ETV solutions, orange triangles show triply eclipsing TESS systems, and green diamonds show resolved triples (Table~\ref{tab:resolved_triples}). The red star marks HD~8375, with error bars spanning the marginal 16th--84th percentiles of $a_C$ and $\Phi$. The grey band in panel~(a) marks the classical quadrupole KL window ($39.2^\circ$--$140.8^\circ$) for an initially nearly circular test-particle orbit, and the vertical dashed lines at 50 and 100\,au indicate approximate alignment scales from population studies (Section~\ref{sec:context}).}
    \label{fig:context}
\end{figure}

Figure~\ref{fig:context} compares HD~8375 with 50 hierarchical triples spanning outer semimajor axes $a_{\rm out}$ of $0.35$--$68.0$\,au. We adopt mutual inclinations from eclipse-timing variation (ETV) models for eight Kepler systems followed up with TESS \citep{2016MNRAS.455.4136B,2025A&A...695A.209B} and from photodynamical models for 28 triply eclipsing systems observed by TESS \citep{2022MNRAS.513.4341R,2023MNRAS.521..558R,2024A&A...686A..27R,2025A&A...703A.153B}. The remaining 14 systems are resolved triples with unambiguous mutual inclinations derived from astrometric and spectroscopic constraints. Their values of $a_{\rm out}$ and $\Phi$, along with their references, are listed in Table~\ref{tab:resolved_triples}.

The distribution in Fig.~\ref{fig:context} reflects strong selection effects. The eclipsing systems in this sample have $a_{\rm out}\lesssim 4$\,au and predominantly low mutual inclinations. In particular, requiring third-body eclipses favours compact, nearly coplanar systems. At larger separations, longer orbital periods make it harder to constrain both orbits and identify their ascending nodes. In terms of outer semimajor axis, HD~8375 ($a_C=22.9^{+2.6}_{-2.0}$\,au) falls between HIP~17895 ($18.6$\,au, $\Phi=26^\circ$) and HIP~55691 ($68.0$\,au, $\Phi=6.5^\circ$), the only comparison system beyond 20\,au. This sample therefore cannot constrain the intrinsic distribution of $\Phi$ or independently test the proposed alignment transition at separations of $\sim50$--$100$\,au \citep{2017ApJ...844..103T,2026ApJ...998..151T}.

Even so, HD~8375 illustrates how Gaia DR4 epoch astrometry expands access to three-dimensional orbital architectures. Unlike compact eclipsing triples or bright systems amenable to optical long-baseline interferometry, HD~8375 pairs a spatially unresolved 84-day SB1 with a decades-long outer companion observed over a short imaging arc. Its mildly misaligned configuration ($\Phi=16.5^{+3.2}_{-3.4}{}^\circ$) lies well below the classical quadrupole KL window ($39.2^\circ$--$140.8^\circ$) and is compatible with the tendency towards approximate orbit alignment seen at separations below $\sim 50$--$100$\,au \citep{2017ApJ...844..103T,2026ApJ...998..151T}, while its outer eccentricity ($e_C=0.536^{+0.042}_{-0.038}$) remains relatively high. Combining Gaia DR4 epoch astrometry with archival RVs and high-resolution imaging for larger samples will make direct measurements of $\Phi$ across the $10$--$100$\,au regime increasingly accessible.

\subsection{Secular dynamics}
\label{sec:secular}

The three-dimensional orbital architecture from the joint fit allows us to investigate the secular dynamics of HD~8375. In hierarchical triple systems, gravitational perturbations from an outer companion can induce coupled oscillations of the inner eccentricity and mutual inclination through the KL mechanism \citep{1962AJ.....67..591K,1962P&SS....9..719L,2016ARA&A..54..441N}. In the quadrupole and test-particle limits, initially nearly circular orbits are susceptible to KL excitation within the classical mutual-inclination range of approximately $39.2^\circ$--$140.8^\circ$. The mutual inclination of HD~8375, $\Phi=16.5^{+3.2}_{-3.4}\,^\circ$, lies well below this range. However, the finite angular momenta of both orbits and the substantial outer eccentricity can modify the secular behaviour beyond the classical approximation \citep{2015MNRAS.447..747L,2021MNRAS.500.3481H}.

We first define the characteristic timescales and relative strength of the secular interactions. The quadrupole perturbation timescale \citep{2015MNRAS.452.3610A} and the period of inner apsidal precession induced by general relativity (GR) are given by
\begin{align}
    t_{\rm KL} &= \frac{8}{15\pi}\frac{M_{ABC}}{M_C}
    \frac{P_C^2}{P_B}(1-e_C^2)^{3/2},
    \label{eq:tkl}\\
    t_{\rm GR} &= \frac{P_Ba_Bc^2(1-e_B^2)}{3GM_{AB}},
    \label{eq:tgr}
\end{align}
where $c$ is the speed of light. The relative strength of the octupole interaction is characterised by the magnitude of the dimensionless parameter \citep{2015MNRAS.447..747L,2016ARA&A..54..441N}
\begin{equation}
    \epsilon_{\rm oct}=\frac{M_A-M_B}{M_{AB}}
    \frac{a_B}{a_C}\frac{e_C}{1-e_C^2}.
    \label{eq:octupole}
\end{equation}

Evaluating these quantities across the joint orbital posterior yields $t_{\rm KL}=10.6^{+2.7}_{-1.9}$\,kyr, $t_{\rm GR}=1.975^{+0.035}_{-0.036}$\,Myr, and $|\epsilon_{\rm oct}|=0.0103\pm0.0005$. In the present low-inclination configuration, $t_{\rm KL}$ characterises the strength of the quadrupole perturbation rather than the period of an actual KL oscillation. The ratio $t_{\rm GR}/t_{\rm KL}=187^{+41}_{-38}$ indicates that relativistic precession is nearly two orders of magnitude slower than the quadrupole interaction. Although the octupole term is relatively weak, it may introduce additional secular modulation owing to the eccentric outer orbit.

We also evaluate the hierarchical stability of the system using the empirical criterion of \citet{2001MNRAS.321..398M}. With the outer mass ratio defined as $q=M_C/M_{AB}$, the critical semimajor-axis ratio is
\begin{equation}
    \left(\frac{a_C}{a_B}\right)_{\rm crit}
    =2.8\left(1-\frac{0.3\Phi}{\pi}\right)
    \frac{[(1+q)(1+e_C)]^{2/5}}{(1-e_C)^{6/5}},
    \label{eq:stability}
\end{equation}
where $\Phi$ is in radians. The ratio $a_C/a_B$ exceeds the critical value by a factor of $5.60^{+0.16}_{-0.15}$, with a minimum of 4.96 across the saved posterior samples. All sampled orbital configurations therefore satisfy this criterion by a wide margin.

To investigate the secular evolution beyond these analytical diagnostics, we randomly select 128 paired inner and outer orbital solutions from the joint posterior without replacement. The orbital elements are converted into eccentricity and dimensionless angular-momentum vectors, which are evolved using the double-averaged secular equations of \citet{2015MNRAS.447..747L}. We consider three dynamical models with identical initial conditions: quadrupole order, quadrupole plus octupole order, and quadrupole plus octupole order including first post-Newtonian (1PN) apsidal precession of the inner orbit. Both orbits are evolved simultaneously with finite masses and mutual angular-momentum exchange, while holding the stellar masses fixed and neglecting tidal dissipation, rotational distortion, and external perturbations.

The secular equations are integrated for 1\,Myr using the adaptive eighth-order DOP853 integrator, with orbital states recorded every 250\,yr. This duration spans approximately 94 characteristic quadrupole timescales, one nominal octupole perturbation timescale estimated as $t_{\rm KL}/|\epsilon_{\rm oct}|$, and half the relativistic apsidal precession period.

\begin{figure*}
    \centering
    \includegraphics[width=.82\textwidth]{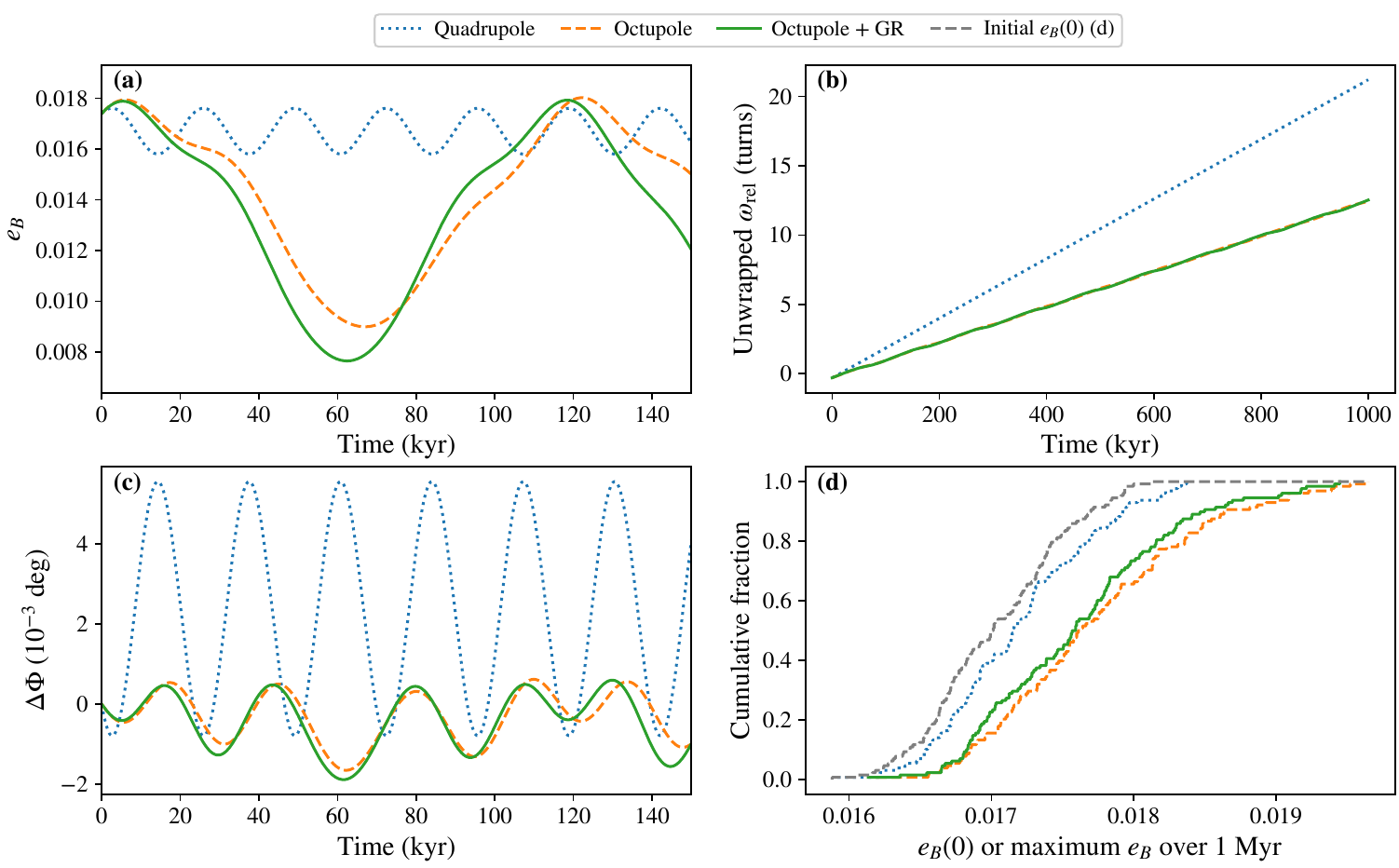}
    \caption{Secular evolution of HD~8375 for three dynamical models of increasing complexity: quadrupole, quadrupole plus octupole, and quadrupole plus octupole including 1PN apsidal precession. The time series show the inner eccentricity, the variation in mutual inclination, and the accumulated circulation of the argument of periastron of the inner orbit relative to the outer orbital plane for a representative posterior sample. The empirical cumulative distributions show the maximum inner eccentricity recorded for each of the 128 trajectories over 1\,Myr. All three models use identical initial conditions.}
    \label{fig:evolution}
\end{figure*}

Figure~\ref{fig:evolution} shows the secular evolution of a representative posterior sample and the empirical cumulative distributions of the maximum inner eccentricities across the 128 initial conditions. The median maximum inner eccentricities are 0.01716, 0.01762, and 0.01758 for the quadrupole, quadrupole plus octupole, and quadrupole plus octupole with 1PN models, respectively, and the corresponding highest eccentricities recorded across all integrations are 0.01837, 0.01965, and 0.01945. The octupole interaction introduces additional low-amplitude eccentricity modulation; relativistic precession has little effect on the evolution. In the model including both octupole perturbations and GR, the peak-to-peak variation in mutual inclination remains below $0.005^\circ$ in every integration, and the argument of periastron of the inner orbit relative to the outer orbital plane circulates through at least six full cycles in each trajectory.

We verify the numerical accuracy of the secular integrations by monitoring the conservation of total angular momentum and the secular Hamiltonian. The maximum drift in total angular momentum remains below $10^{-14}$ in units of the circular outer orbital angular momentum, and that in the secular Hamiltonian remains below $10^{-9}$ in units of the quadrupole energy scale. Additional integrations with tighter tolerances and finer output sampling yield differences in the inner eccentricity below $10^{-8}$ at common output epochs. A quadrupole-order test in the test-particle limit with an initially near-circular orbit and a mutual inclination of $65^\circ$ reproduces the analytical maximum eccentricity to within $2\times10^{-5}$.

To test the double-averaged approximation, we perform direct Newtonian three-body integrations over 20\,kyr for a small subset of posterior samples using the WHFast integrator \citep{2015MNRAS.452..376R} implemented in \texttt{REBOUND} \citep{2012A&A...537A.128R}, with a time step of $P_B/40$. Across this subset, the maximum absolute differences in mutual inclination between the direct integrations and the corresponding octupole-order secular solutions range from $0.008^\circ$ to $0.020^\circ$. For one of these samples, the maximum eccentricity difference is approximately $5\times10^{-4}$. Halving the time step for this sample produces changes below $10^{-5}$ in eccentricity and $10^{-5}{}^\circ$ in mutual inclination, much smaller than the differences between the direct and secular solutions.

These inclination differences reflect short-period perturbations that are retained in the direct integrations but averaged out in the secular model \citep{2016MNRAS.458.3060L}. For the same sample, averaging the direct-integration output over the outer orbital period reduces the peak-to-peak variation in mutual inclination from $0.017^\circ$ to $1.2\times10^{-3}\,^\circ$, comparable to the secular prediction of approximately $10^{-3}\,^\circ$. Aside from a small systematic offset between the period-averaged and secular solutions, both yield low-amplitude inclination evolution; the double-averaged model captures the secular behaviour rather than instantaneous orbital-element variations.

The absence of significant eccentricity excitation even in the purely Newtonian secular models indicates that GR precession is not required to prevent large-amplitude KL oscillations in the present orbital configuration. Instead, the numerical results are consistent with the low mutual inclination of the system. Combined with the wide margin above the empirical stability threshold, they suggest that HD~8375 is a well-separated hierarchical triple undergoing low-amplitude secular evolution. Our analysis characterises the dynamics of the present-day orbital configuration and does not exclude KL-driven evolution at earlier stages of the system's history.

\section{Conclusions}
\label{sec:conclusions}

We have determined the dynamical masses and three-dimensional orbital architecture of the hierarchical triple system HD~8375 by jointly modelling ground-based and Gaia radial velocities, Keck/NIRC2 direct-imaging positions, and Gaia DR4 epoch astrometry. Fitting the along-scan measurements directly with a double-Keplerian model provides a physical description of both the short-period inner and long-period outer orbits.

Gaia AL astrometry breaks the mass--inclination degeneracy of the inner binary, constraining its inclination to $i_B=147.15\pm0.29\,^\circ$ and its dynamical mass to $M_B=0.2761^{+0.0056}_{-0.0054}\,M_\odot$. For the outer companion C, the joint fit yields $M_C=0.505^{+0.013}_{-0.012}\,M_\odot$, $P_C=72.4^{+13.0}_{-9.5}$\,yr, and $e_C=0.536^{+0.042}_{-0.038}$, markedly revising the solution obtained without AL astrometry. Together, the two orbits have a mutual inclination of $\Phi=16.5^{+3.2}_{-3.4}\,^\circ$, showing that HD~8375 is a mildly misaligned hierarchical triple.

The proper-motion anomalies predicted from the joint orbital posterior agree reasonably well with the HGCA measurements, which are excluded from the orbital fit. The predicted distributions overlap the observed uncertainty regions at both the Hipparcos and Gaia epochs, and the predicted Gaia declination component agrees with the measurement.

Secular integrations of 128 initial conditions drawn from the joint posterior show no large-amplitude Kozai--Lidov oscillations over 1\,Myr, and all sampled configurations satisfy the empirical hierarchical stability criterion by a wide margin. The inner orbit remains nearly circular, with eccentricities below 0.020 at all saved epochs when both octupole perturbations and relativistic precession are included. The absence of significant eccentricity excitation in the purely Newtonian integrations indicates that this behaviour is primarily due to the present low mutual inclination rather than relativistic suppression. Combining Gaia DR4 epoch astrometry with archival RVs and short-arc direct imaging thus enables full three-dimensional orbital solutions for hierarchical triples with unresolved inner binaries, expanding mutual-inclination constraints into the sparsely sampled $10$--$100$\,au regime.

Extending this framework to fainter substellar and planetary companions will aid target selection, orbital prediction, and dynamical mass measurements for current and upcoming space-based high-contrast imagers, such as the Roman Coronagraph Instrument \citep{2023SPIE12680E..0TB} and the Cool Planet Imaging Coronagraph (CPI-C) on the Chinese Space Station Survey Telescope \citep{2026RAA....26e5021D,2026AJ....172..212Z}.

\section*{Acknowledgements}

We acknowledge support from the China Manned Space Project (science research grants CMS-CSST-201906 and CMS-CSST-2025-A18) and the National Natural Science Foundation of China (NSFC; grant nos. U2031210 and 11827804). Y.Z. acknowledges support from the Special Research Assistant Project of the Chinese Academy of Sciences, and the Jiangsu Funding Program for Excellent Postdoctoral Talent (grant 2024ZB178).

This work has made use of data from the European Space Agency (ESA) mission {\it Gaia} (\url{https://www.cosmos.esa.int/gaia}), processed by the {\it Gaia} Data Processing and Analysis Consortium (DPAC, \url{https://www.cosmos.esa.int/web/gaia/dpac/consortium}). Funding for the DPAC has been provided by national institutions, in particular the institutions participating in the {\it Gaia} Multilateral Agreement.

\section*{Data availability}

All observational data used in this work are publicly available from the sources described in Section~\ref{sec:obs}. The Gaia DR4 data can be accessed through the Gaia Archive (\url{https://gea.esac.esa.int/archive/}) under the source identifier 319946961581873280. The RV measurements used in the orbital analysis are listed in Table~\ref{tab:rvdata}. The posterior samples are available from the corresponding author upon reasonable request.

The custom Python codes used for the orbital inference and dynamical analysis are available from the corresponding author upon reasonable request.

\bibliographystyle{mnras}
\bibliography{bibtex/bibtex}

\onecolumn
\appendix
\makeatletter
\renewcommand{\fps@table}{htbp}
\makeatother

\section{Radial velocity measurements}
\label{app:rvdata}

Table~\ref{tab:rvdata} lists the 98 RV measurements used in the orbital analysis, comprising 61 ground-based measurements and 37 Gaia RVS measurements.

\begin{table*}
    \caption{Radial velocity measurements of HD~8375 used in this work.}
    \label{tab:rvdata}
    \centering
    \small
    \setlength{\tabcolsep}{3pt}
    \renewcommand{\arraystretch}{1.18}
    \begin{tabular*}{\linewidth}{@{\extracolsep{\fill}}rrr@{\quad}rrr@{\quad}rrr@{\quad}rrr@{}}
      \hline
      \multicolumn{3}{c}{Hamilton (CLS)} & \multicolumn{3}{c}{Hamilton (TRENDS)} &
      \multicolumn{3}{c}{HIRES} & \multicolumn{3}{c}{Gaia RVS}\\
      BJD$'$ & RV & $\sigma$ & BJD$'$ & RV & $\sigma$ & BJD$'$ & RV & $\sigma$ & BJD$'$ & RV & $\sigma$\\\hline
      3256.961914 & -3498.233 & 6.667 & 3708.725766 & 5528.200 & 6.240 & 6098.133247 & -4820.758 & 1.128 & 6897.920890 & 11757.606 & 177.318 \\
      3256.984375 & -3468.534 & 7.007 & 3708.750766 & 5530.830 & 5.490 & 6100.108858 & -5108.005 & 1.093 & 7022.562895 & 3768.034 & 147.313 \\
      3326.716797 & -3054.087 & 5.620 & 4021.860777 & -1261.400 & 9.150 & 6149.026357 & 4380.619 & 0.978 & 7047.127492 & 7269.736 & 153.624 \\
      3326.737305 & -3055.529 & 5.936 & 4034.861777 & 3436.290 & 7.470 & 6154.044901 & 3668.523 & 0.947 & 7255.867082 & 8586.681 & 154.186 \\
      3327.755859 & -3243.939 & 6.954 & 4070.777777 & 78.870 & 6.610 & 6154.139909 & 3652.373 & 0.974 & 7426.842269 & 8261.177 & 147.438 \\
      3327.778320 & -3243.197 & 6.775 & 4274.996774 & -770.380 & 7.260 & 6164.119068 & 700.401 & 0.964 & 7448.915009 & 3166.040 & 152.444 \\
      3577.973762 & -2896.128 & 7.996 & 4737.842761 & 1824.030 & 6.160 & 6173.095073 & -2485.570 & 1.174 & 7577.851343 & 12652.461 & 148.274 \\
      3577.994282 & -2892.694 & 7.257 & 5060.954762 & 5510.280 & 6.200 & 6193.055772 & -5167.143 & 1.011 & 7610.586949 & 3372.334 & 147.613 \\
      3602.865012 & -751.755 & 5.478 & 5060.968762 & 5501.750 & 6.860 & 6193.961717 & -5060.162 & 0.987 & 7727.440336 & 10075.819 & 147.250 \\
      3602.887477 & -752.055 & 5.550 & 5091.868761 & -3448.100 & 6.650 & 6202.958773 & -2966.467 & 1.295 & 7727.514339 & 10340.817 & 151.983 \\
      3641.864907 & 3566.180 & 5.362 & 5091.881761 & -3452.500 & 6.450 & 6207.929540 & -1230.751 & 1.130 & 7734.517775 & 12445.281 & 153.154 \\
      3641.881782 & 3561.927 & 5.526 & 5109.840760 & -2046.180 & 7.710 & 6210.084849 & -418.014 & 1.142 & 7734.693922 & 12442.506 & 154.837 \\
      3669.696354 & -3861.399 & 8.793 & 5109.873760 & -2015.680 & 7.990 & 6265.693731 & -4693.715 & 1.122 & 7773.155398 & 4692.418 & 153.582 \\
      3976.820694 & 3894.510 & 5.702 & 5148.778759 & 4712.080 & 7.270 & 6318.711652 & 4288.917 & 1.265 & 7773.229398 & 4694.884 & 152.891 \\
      3998.873588 & -3050.635 & 6.544 & 5148.794759 & 4717.750 & 7.420 & 6319.724417 & 4145.028 & 1.094 & 7807.514083 & 9021.403 & 147.192 \\
      4073.672431 & -618.631 & 5.188 &  &  &  & 6327.733350 & 2224.474 & 1.139 & 7822.944800 & 12551.279 & 147.581 \\
      4092.660856 & -3767.948 & 10.991 &  &  &  & 6343.725453 & -3247.791 & 1.182 & 7823.018803 & 12669.028 & 152.641 \\
      4135.637905 & 5869.923 & 4.498 &  &  &  & 6474.128288 & 3685.060 & 1.074 & 8005.514604 & 11437.936 & 153.581 \\
      4136.638287 & 5759.881 & 4.577 &  &  &  & 6488.134739 & 4141.069 & 0.954 & 8114.863578 & 3635.828 & 151.730 \\
      4150.644850 & 1887.593 & 5.922 &  &  &  & 6530.150748 & -4853.590 & 1.045 & 8148.759899 & 10597.193 & 147.359 \\
      4170.617211 & -3609.703 & 6.930 &  &  &  & 6908.938688 & 4137.041 & 1.073 & 8148.833898 & 11073.500 & 151.859 \\
      4170.633403 & -3643.773 & 8.024 &  &  &  & 7237.130822 & 5006.471 & 0.931 & 8277.339166 & 4767.652 & 153.642 \\
      4274.978565 & -460.012 & 5.983 &  &  &  &  &  &  & 8294.846224 & 4576.665 & 155.354 \\
      4288.965150 & 4498.092 & 5.725 &  &  &  &  &  &  & 8330.331930 & 13309.239 & 151.440 \\
       &  &  &  &  &  &  &  &  & 8372.226587 & 3483.173 & 147.261 \\
       &  &  &  &  &  &  &  &  & 8372.300599 & 3517.939 & 153.309 \\
       &  &  &  &  &  &  &  &  & 8372.550779 & 3578.209 & 152.050 \\
       &  &  &  &  &  &  &  &  & 8377.554127 & 4036.175 & 151.201 \\
       &  &  &  &  &  &  &  &  & 8377.730294 & 4076.571 & 153.504 \\
       &  &  &  &  &  &  &  &  & 8377.804307 & 3969.237 & 153.621 \\
       &  &  &  &  &  &  &  &  & 8474.079857 & 7541.653 & 152.566 \\
       &  &  &  &  &  &  &  &  & 8494.151218 & 13705.441 & 146.661 \\
       &  &  &  &  &  &  &  &  & 8524.381372 & 6429.199 & 154.674 \\
       &  &  &  &  &  &  &  &  & 8652.063461 & 10886.823 & 147.648 \\
       &  &  &  &  &  &  &  &  & 8652.137474 & 11152.186 & 153.297 \\
       &  &  &  &  &  &  &  &  & 8710.253753 & 3591.922 & 152.101 \\
       &  &  &  &  &  &  &  &  & 8859.620293 & 7352.577 & 149.085 \\
       \hline
    \end{tabular*}
    \par\smallskip
    \begin{minipage}{\linewidth}
        \small
        \textit{Notes.} The ground-based RV measurements are taken from \citet{2021ApJS..255....8R} and \citet{2013ApJ...771...46C}, while the Gaia RVS measurements are retrieved from Gaia DR4 \citep{2026arXiv261204042B}. BJD$'$ denotes $\mathrm{BJD}_{\mathrm{TDB}}-2450000$. Only measurements included in the orbital analysis are listed. Radial velocities and their formal uncertainties are given in $\mathrm{m\,s^{-1}}$. No fitted RV zero points have been subtracted.
    \end{minipage}
\end{table*}

\twocolumn

\section{Likelihood implementation and validation}
\label{app:like}

The covariance matrix of the AL measurements within a transit (equation~(\ref{eq:block})) consists of a diagonal component and a rank-one term describing the additional transit-level scatter. Let
\begin{equation}
    \boldsymbol{D}=\operatorname{diag}(\sigma_i^2+s_{\rm CCD}^2),
\end{equation}
and define $\boldsymbol{v}=\boldsymbol{D}^{-1}\boldsymbol{1}$ and $h=1+s_{\rm tr}^2\boldsymbol{1}^{\rm T}\boldsymbol{v}$. The inverse and determinant of the transit covariance matrix are then given by
\begin{align}
    \boldsymbol{C}^{-1} &= \boldsymbol{D}^{-1}-\frac{s_{\rm tr}^2}{h}\boldsymbol{v}\boldsymbol{v}^{\rm T},\\
    \ln\det\boldsymbol{C} &= \ln\det\boldsymbol{D}+\ln h.
\end{align}
This formulation avoids repeated inversion of individual transit covariance matrices during posterior sampling.

For the analytical marginalisation described in Section~\ref{sec:like}, the generalised least-squares estimate of the linear coefficients is
\begin{equation}
    \widehat{\boldsymbol{\beta}}
    =\boldsymbol{A}^{-1}\boldsymbol{H}^{\rm T}\boldsymbol{C}^{-1}(\boldsymbol{d}-\boldsymbol{m}),
\end{equation}
where $\boldsymbol{m}$ is the nonlinear model prediction excluding the linear terms. The corresponding minimum chi-square is
\begin{equation}
    \chi^2_{\min}=\boldsymbol{r}^{\rm T}\boldsymbol{C}^{-1}\boldsymbol{r},
\end{equation}
with $\boldsymbol{r}=\boldsymbol{d}-\boldsymbol{m}-\boldsymbol{H}\widehat{\boldsymbol{\beta}}$. These quantities are used to evaluate the marginalised likelihood in equation~(\ref{eq:marginal_likelihood}).

As a numerical consistency check, we re-evaluate the likelihood of the highest-likelihood saved sample and reproduce its archived value to within $10^{-11}$. The posterior estimates of the additional white-noise and GP parameters are summarised in Table~\ref{tab:noise}.

\begin{table}
    \caption{Posterior estimates of the noise parameters in the joint orbital fit.}
    \label{tab:noise}
    \centering
    \small
    \renewcommand{\arraystretch}{1.25}
    \begin{tabular*}{\linewidth}{@{\extracolsep{\fill}}llc@{}}
        \hline
        Data set & Parameter & Posterior \\
        \hline
        \multicolumn{3}{l}{\textit{Radial velocities}} \\[2pt]
        Hamilton (CLS)
        & $s_{\rm RV}$ ($\mathrm{m\,s^{-1}}$) & $6.6^{+4.3}_{-4.4}$ \\
        & $A_{\rm GP}$ ($\mathrm{m\,s^{-1}}$) & $19.3^{+5.9}_{-4.5}$ \\
        & $\ell_{\rm GP}$ (d) & $19.8^{+25.8}_{-17.8}$ \\[3pt]
        Hamilton (TRENDS)
        & $s_{\rm RV}$ ($\mathrm{m\,s^{-1}}$) & $1.4^{+3.2}_{-1.1}$ \\
        & $A_{\rm GP}$ ($\mathrm{m\,s^{-1}}$) & $17.6^{+8.2}_{-5.4}$ \\
        & $\ell_{\rm GP}$ (d) & $81.4^{+211.5}_{-52.1}$ \\[3pt]
        HIRES
        & $s_{\rm RV}$ ($\mathrm{m\,s^{-1}}$) & $2.9^{+1.4}_{-1.0}$ \\
        & $A_{\rm GP}$ ($\mathrm{m\,s^{-1}}$) & $9.3^{+5.2}_{-2.7}$ \\
        & $\ell_{\rm GP}$ (d) & $53.5^{+108.9}_{-35.4}$ \\[3pt]
        Gaia RVS
        & $s_{\rm RV}$ ($\mathrm{m\,s^{-1}}$) & $276^{+45}_{-39}$ \\
        & $A_{\rm GP}$ ($\mathrm{m\,s^{-1}}$) & $13.8^{+14.8}_{-9.7}$ \\
        & $\ell_{\rm GP}$ (d) & $11.4^{+227.3}_{-10.9}$ \\
        \hline
        \multicolumn{3}{l}{\textit{Direct imaging}} \\[2pt]
        NIRC2
        & $s_{\rm NIRC2}$ (mas) & $1.21^{+0.85}_{-0.76}$ \\[3pt]
        \hline
        \multicolumn{3}{l}{\textit{Astrometry}} \\[2pt]
        Gaia AL
        & $s_{\rm CCD}$ (mas) & $0.011^{+0.010}_{-0.007}$ \\
        & $s_{\rm tr}$ (mas) & $0.042^{+0.008}_{-0.007}$ \\
        \hline
    \end{tabular*}
    \par\smallskip
    \begin{minipage}{\linewidth}
        \small
        \textit{Notes.} The reported values are posterior medians, with lower and upper uncertainties corresponding to the 16th and 84th percentiles. The GP correlation timescales are expressed in physical units.
    \end{minipage}
\end{table}

\section{Resolved triples in the comparison sample}
\label{app:resolved_triples}

Table~\ref{tab:resolved_triples} lists the 14 resolved triples shown in Fig.~\ref{fig:context} in order of increasing outer semimajor axis. We check the multiplicity of each system against the Multiple Star Catalog \citep{2018ApJS..235....6T}. Because a visual orbit alone leaves a $180^\circ$ ambiguity in the longitude of the ascending node \citep{2017ApJ...844..103T}, we require spectroscopic evidence identifying the ascending nodes of both orbits.

The outer semimajor axis $a_{\rm out}$ describes the orbit of the tertiary relative to the centre of mass of the inner binary. We convert angular semimajor axes to au using the adopted distance or, equivalently, by dividing by the parallax in the same units. We retain the full range $0^\circ\leq\Phi\leq180^\circ$.

\begin{table}
    \caption{Resolved triples in Fig.~\ref{fig:context}.}
    \label{tab:resolved_triples}
    \centering
    \small
    \setlength{\tabcolsep}{3pt}
    \renewcommand{\arraystretch}{1.12}
    \begin{tabular*}{\columnwidth}{@{\extracolsep{\fill}}lrrl@{}}
        \hline
        System & $a_{\rm out}$ & $\Phi$ & Reference \\
               & (au) & (deg) & \\
        \hline
        Algol             & 2.69  & 90.2  & \citealt{2012ApJ...752...20B} \\
        V819~Her\textsuperscript{a} & 5.08 & 33.5 & \citealt{2011ApJ...728..111O} \\
        HD~173093         & 6.06  & 90    & \citealt{2022AJ....164..184G} \\
        $\kappa$~Peg\textsuperscript{b} & 8.01 & 47.5 & \citealt{2021AJ....161...40G} \\
        GW~Ori            & 8.89  & 13.9  & \citealt{2020Sci...369.1233K} \\
        HIP~103987        & 9.46  & 6.2   & \citealt{2017ApJ...838...54T} \\
        $\eta$~Vir\textsuperscript{c} & 10.6 & 30.8 & \citealt{2003AJ....125.2630H} \\
        HIP~64836         & 11.9  & 10.0  & \citealt{2025AJ....169..124T} \\
        $\alpha$~Del      & 12.7  & 159.8 & \citealt{2021AJ....161...40G} \\
        HIP~111805        & 13.9  & 2.5   & \citealt{2017ApJ...838...54T} \\
        HIP~101955        & 14.5  & 64.8  & \citealt{2017ApJ...838...54T} \\
        HIP~65026         & 15.4  & 11.3  & \citealt{2019AJ....158..167T} \\
        HIP~17895         & 18.6  & 26    & \citealt{2026AJ....171..109T} \\
        HIP~55691         & 68.0  & 6.5   & \citealt{2025AJ....170..143T} \\
        \hline
    \end{tabular*}
    \par\smallskip
    \begin{minipage}{\linewidth}
        \small
        \textit{Notes.} This table lists the central values plotted in Fig.~\ref{fig:context}, rounded for display.

        \textsuperscript{a} For V819~Her, $a_{\rm out}$ is taken from Table~5 of \citet{2006A&A...446..723M} and $\Phi$ from \citet{2011ApJ...728..111O}.

        \textsuperscript{b} For $\kappa$~Peg, we calculate $\Phi$ from equation~(\ref{eq:mutual_inclination}) using the combined solution in Table~5 of \citet{2021AJ....161...40G}.

        \textsuperscript{c} For $\eta$~Vir, we use the angular semimajor axis of 134\,mas and the Gaia DR2 parallax of 12.69\,mas listed in the Multiple Star Catalog.
    \end{minipage}
\end{table}

\bsp
\label{lastpage}
\end{document}